\PassOptionsToPackage{dvipsnames}{xcolor}
\documentclass[nolineno,a4paper,UKenglish,cleveref,autoref,thm-restate]{socg-lipics-v2021}
\hideLIPIcs

\usepackage{booktabs,todonotes}
\usepackage{xspace}

\usepackage[most]{tcolorbox}
\graphicspath{{figures/}}
\mathcode`l="8000
\begingroup
\makeatletter
\lccode`\~=`\l
\DeclareMathSymbol{\lsb@l}{\mathalpha}{letters}{`l}
\lowercase{\gdef~{\ifnum\the\mathgroup=\m@ne \ell \else \lsb@l \fi}}%
\endgroup

\newcommand{\EMPH}[1]{\emph{\textcolor{red!60!black}{#1}}}

\newcommand{\ecc}{\ensuremath{\mathrm{ecc}}}
\newcommand{\tildeo}{\ensuremath{\widetilde{O}}}

\newtcolorbox{problembox}[1][]{
  enhanced,
  breakable,
  sharp corners,
  colback=white,
  colbacktitle=white,
  coltitle=black,
  colframe=lipicsLineGray,
  boxrule=0pt,
  toprule=0.6pt,
  bottomrule=0.6pt,
  titlerule=0.6pt,
  boxsep=0pt,
  left=6pt,
  right=6pt,
  top=7pt,
  bottom=7pt,
  toptitle=6pt,
  bottomtitle=6pt,
  before skip=10pt,
  after skip=10pt,
  title={Problem},
  fonttitle=\sffamily\bfseries,
  #1
}

\newenvironment{problemio}
{%
  \fontsize{10}{13}\selectfont%
  \begin{list}{}{%
    \settowidth{\labelwidth}{\sffamily\bfseries Input:}%
    \setlength{\labelsep}{0.7em}%
    \setlength{\leftmargin}{\dimexpr\labelwidth+\labelsep\relax}%
    \setlength{\rightmargin}{0pt}%
    \setlength{\itemindent}{0pt}%
    \setlength{\listparindent}{0pt}%
    \setlength{\topsep}{0pt}%
    \setlength{\partopsep}{0pt}%
    \setlength{\parsep}{0pt}%
    \setlength{\itemsep}{2pt}%
  }%
}
{%
  \end{list}%
}

\title{Diameter Computation and Distance Oracles for Disk Graphs via Farthest-Color Voronoi Diagrams}
\titlerunning{Diameter Computation and Distance Oracles for Disk Graphs}
\author{Sang Won Bae}{Kyonggi University}{swbae@kgu.ac.kr}{}{}
\author{Eunjin Oh}{Pohang University of Science and Technology}{eunjin.oh@postech.ac.kr}{}{}
\author{Evanthia Papadopoulou}{Università della Svizzera italiana (USI)}{evanthia.papadopoulou@usi.ch}{}{}
\author{Seojin Yoon}{Pohang University of Science and Technology}{sjyoon@postech.ac.kr}{}{}
\authorrunning{S. W. Bae, E. Oh, E. Papadopoulou, and S. Yoon}
\Copyright{Sang Won Bae, Eunjin Oh, Evanthia Papadopoulou, and Seojin Yoon}


\begin{document}
\maketitle
\begin{abstract}
We study multicolored farthest-color Voronoi diagrams and their applications to distance problems in disk graphs. For $n$ point  sites in the plane, each associated with subsets of $k$ colors, we show that the unweighted farthest-color Voronoi diagram has complexity $O(nk)$, while the additively weighted farthest-color Voronoi diagram has complexity $O(nk^2)$ and can be computed in $\tildeo(nk^2)$ time. As applications, we compute the diameter of an arbitrary disk graph in expected $\tildeo(n^{2-1/16})$ time, resolving the open question of 
Chan, Chang, Gao, Kisfaludi-Bak, Le, and Zheng (FOCS'25) 
whether a truly subquadratic algorithm exists, and improve the expected running time for unit-disk graphs from $\tildeo(n^{2-1/18+o(1)})$ to $\tildeo(n^{2-1/12})$. Moreover, our algorithm is not only faster, but also arguably simpler than 
the previously-best known algorithm for unit-disk graphs.
We further give an exact distance oracle for disk graphs with expected $\tildeo(n^{2-1/24})$ preprocessing time, $\tildeo(n^{2-1/24})$ space, and deterministic $\tildeo(1)$ query time.

\end{abstract}

\newpage
\section{Introduction}
Given a family $\mathcal D$ of $n$ geometric objects, its \EMPH{intersection graph} is
an undirected graph
where each vertex corresponds to an object of $\mathcal D$,
and two vertices are adjacent if and only if the corresponding objects intersect.
Important examples include \EMPH{unit-disk graphs}, \EMPH{disk graphs}, \EMPH{unit-square graphs}, and \EMPH{square graphs}, which are defined as intersection graphs of unit disks, disks of arbitrary radii, axis-aligned unit squares, and axis-aligned squares of arbitrary size, respectively.
Geometric intersection graphs model spatial relationships and arise in wireless communication networks. For example, unit-disk graphs provide an idealized model in which vertices represent devices with a common communication range, and two vertices are adjacent if and only if the corresponding devices are within that range of each other~\cite{10.1145/941079.941089}.
Motivated by these applications, distance-related problems in geometric intersection graphs have been extensively studied~\cite{an_et_al:LIPIcs.SoCG.2025.7,brewer2025optimal,chan2025truly,chan2026charting,chang_et_al:LIPIcs.SoCG.2024.38,de2025nlog}.
In this setting, the graph is given by its geometric objects alone, without adjacency lists. A central goal is to solve these distance-related problems in  subquadratic time, without explicitly listing all edges.

A common approach to solving distance-related problems directly from the geometric representation is to use geometric data structures to implement basic graph operations efficiently.
For example, breadth-first search on a disk graph repeatedly finds an undiscovered disk intersecting the disk currently being processed.
An implicit representation of a \EMPH{dynamic additively weighted Voronoi diagram} returns, for a query point $x$, an undiscovered disk $D$ minimizing $\|x-c_D\|-r_D$, where $c_D$ and $r_D$ are the center and radius of $D$, respectively. %
A query disk centered at $x$ with radius $r$ intersects an undiscovered disk if and only if this minimum is at most $r$.
Deleting disks as they are discovered allows breadth-first search to proceed without enumerating all edges.
Additively weighted Voronoi diagrams serve as a key geometric tool in $O(n\log n)$-time algorithms for single-source shortest paths in unweighted disk graphs~\cite{brewer2025optimal,de2025nlog} and in a near-linear-time algorithm for weighted disk graphs~\cite{an_et_al:LIPIcs.SoCG.2025.7}.
In particular, recent advances in dynamic additively weighted Voronoi diagrams in~\cite{kaplan2020dynamic,doi:10.1137/20M1388371} have played an important role in obtaining efficient shortest-path algorithms for disk graphs.

\begin{figure}[t]
  \centering
  \begin{minipage}{0.7\linewidth}
    \centering
    \includegraphics[width=\linewidth]{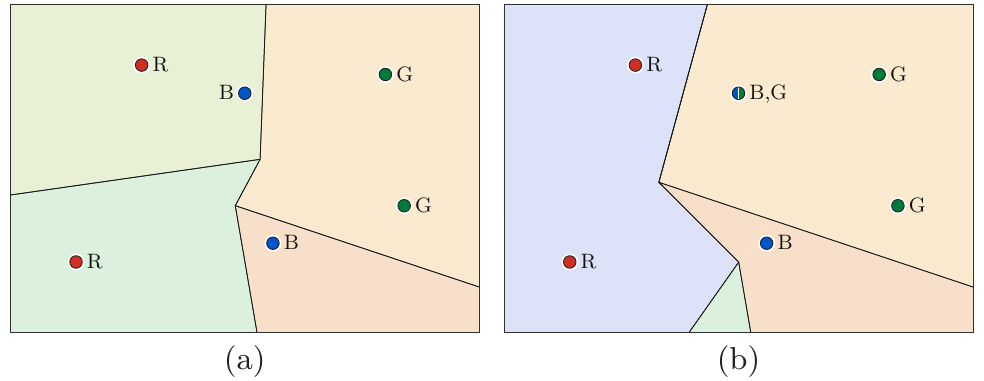}

  \end{minipage}
  \caption{Unweighted farthest-color Voronoi diagrams for the same set of sites. (a) Each site is associated with one color. (b) One site is associated with two colors, B and G. The labels R, B, and G denote red, blue, and green, respectively. }
  \label{fig:fcvd-example}
\end{figure}

In this paper, we introduce another geometric tool for solving several distance-related problems on geometric intersection graphs: the \EMPH{additively weighted multicolored farthest-color Voronoi diagram} (FCVD).
To the best of our knowledge, our work is the first to apply this type of diagram to distance-related problems in geometric intersection graphs
although farthest-color Voronoi diagrams have been studied since the early 1990s~\cite{huttenlocher1993upper}. For these applications, we consider an extension that allows \emph{additive weights} and \emph{multiple colors} per site. 
More specifically, let $[k] :=\{1,2,\ldots,k\}$ denote a set of $k$ colors, and 
let $S$ be a set of $n$ point sites in the plane, where each site $s$ is associated with a set $L(s)\subseteq [k]$ of colors and a weight $w(s)\ge0$.
For each color $i$, let $S_i=\{s\in S:i\in L(s)\}$. 
For a point $x\in\mathbb{R}^2$, the weighted distance to color $i$ is the minimum weighted distance to a site of that color, and the farthest-color distance is the maximum of these distances:
$d_i(x)=\min_{s\in S_i}\bigl(\|x-s\|-w(s)\bigr)$ and $F(x)=\max_{i\in [k]}d_i(x)$. 
The additively weighted multicolored farthest-color Voronoi diagram is the subdivision of the plane induced by the {Voronoi regions} of the sites in $S$ and their boundaries. For each site $s\in S$, its \EMPH{Voronoi region} is the interior of the set of points $x\in\mathbb{R}^2$ such that $\|x-s\|-w(s)=d_i(x)=F(x)$ for some $i\in L(s)$.
The color $i$ may vary within a Voronoi region, but the site $s$ remains fixed.
Moreover, a Voronoi region is not necessarily connected. 
When every site is associated with exactly one color, we omit the qualifier \emph{multicolored}.
When all weights are equal, we omit the qualifier \emph{additively weighted}.
Figure~\ref{fig:fcvd-example} illustrates the diagram in the unweighted setting.

\subparagraph{Applications: diameter and distance oracle.}
Our main application is the first truly subquadratic-time algorithm for computing the diameter of disk graphs, resolving an open problem posed by Chan, Chang, Gao, Kisfaludi-Bak, Le, and Zheng~\cite{chan2025truly}. For unit-disk graphs, our new structural result for multicolored farthest-color Voronoi diagrams further improves the previous best running time of Chan et al.~\cite{chan2025truly}. 

The \EMPH{diameter} of a graph $G$ is the maximum shortest-path distance between any two vertices of $G$.
For square graphs, Chan et al.~\cite{chan2025truly} obtained a truly subquadratic-time diameter algorithm using a data structure for  \EMPH{rainbow intersection searching}:
given a set $\mathcal D$ of geometric objects, each associated with colors from $[k]$, preprocess the objects so that, for a query object $Q$, 
one can test whether $Q$ intersects at least one input object of each color.
Their data structure for squares uses a reduction to orthogonal range searching and does not directly extend to unit disks.
Their unit-disk algorithm instead adapts the framework to use a data structure for a restricted geometric setting, resulting in a more involved procedure. Their approach does not directly extend to disks of arbitrary radii, for which they left open whether the diameter can be computed in truly subquadratic time. 

In this paper, we take a more direct approach by developing data structures for rainbow intersection searching on unit disks and disks of arbitrary radii. Our starting point is a simple observation connecting this problem to additively weighted multicolored farthest-color Voronoi diagrams.
More specifically, we 
represent each input disk by a point  site at its center, with weight equal to its radius and with the same colors.
A query disk centered at $x$ with radius $r$ intersects an input disk represented by $s$ precisely when $\|x-s\|-w(s)\le r$.
Thus the rainbow query succeeds exactly when the weighted farthest-color distance satisfies $F(x)\le r$.
Although this observation is simple and farthest-color Voronoi diagrams have been studied for decades, its relevance to rainbow intersection searching appears not to have been previously recognized. In fact, combining the classical farthest-color Voronoi construction~\cite{huttenlocher1993upper} with the framework of~\cite{chan2025truly} already yields a simpler algorithm that matches the running time of Chan et al. for computing the diameter of unit-disk graphs.

Our Voronoi-based approach also yields an exact distance oracle for disk graphs with truly subquadratic preprocessing time and space and polylogarithmic query time.
An \EMPH{exact distance oracle} preprocesses $G$ and returns the shortest-path distance $\operatorname{dist}_G(u,v)$ between any queried pair of vertices $u$ and $v$.
Chan et al.~\cite{chan2025truly} obtained these guarantees for square and unit-disk graphs. For disks of arbitrary radii, they established the existence of an oracle with truly subquadratic space and polylogarithmic query time, but constructing such an oracle in truly subquadratic time remained open.

\subsection{Our results}
Our main technical contributions are structural and algorithmic results for multicolored farthest-color Voronoi diagrams and their application to rainbow intersection searching. This yields new algorithms for diameter computation and exact distance oracles in disk graphs.

\subparagraph{Technical contribution: FCVD.}
As a starting point, we adapt the classical construction of Huttenlocher, Kedem, and Sharir~\cite{huttenlocher1993upper} to multicolored sites with additive weights. For $n$ unweighted sites, each associated with one of $k$ colors, they showed that the farthest-color Voronoi diagram has complexity $\tildeo(nk)$ and can be constructed in $\tildeo(nk)$ time. A key property used in their construction is that nearest-site Voronoi cells are star-shaped with respect to their sites. We observe that this property also holds for nonempty additively weighted cells, allowing us to adapt the construction to weighted sites. For a site associated with multiple colors, we introduce a copy for each color and handle the degeneracies caused by coincident copies. This yields the following bound in terms of the total number of site--color pairs.

\begin{restatable}{lemma}{weightedmulticolored}\label{lem:weighted-multicolored}
Let $S$ be a set of $n$ planar sites, each with a nonnegative weight and a nonempty color set $L(s)\subseteq [k]$.
We can construct the additively-weighted multicolored farthest-color Voronoi diagram of complexity $O(nk^2)$ in $\tildeo(nk^2)$ time.
\end{restatable}

We then obtain the combinatorial bound of $O(nk)$
for the unweighted multicolored diagram,
which is substantially stronger than
the bound of Lemma~\ref{lem:weighted-multicolored}.

\begin{restatable}{lemma}{multicoloredcomplexity}\label{lem:multilabel-complexity}
The multicolored farthest-color Voronoi diagram of $n$ points, each associated with a subset of $[k]$, in the plane has complexity $O(nk)$.
\end{restatable}

Beyond the improved bound, we believe that our approach provides a new perspective on farthest-color Voronoi diagrams, which is of independent interest. Previous analyses of farthest-color Voronoi diagrams have focused on studying the structure of their Voronoi regions and vertices~\cite{bae2025higher,huttenlocher1993upper,mantas2025farthest}. 
Instead, our approach relates the vertices of the multicolored FCVD to the \emph{turning angles} of unions of ordinary nearest-site Voronoi cells.
More specifically, for each site $p$ and color $i$, we consider the Voronoi cell of $p$ in the ordinary nearest-site diagram of $S_i\cup\{p\}$. We form two unions of these cells: one over all colors and the other over colors not associated with $p$. Each cell is convex and contains $p$, so although these unions may have many corners, the sum of the absolute turning angles along their boundaries is $O(k)$. A vertex $v$ of the multicolored FCVD corresponds to corners in the unions associated with the three sites defining $v$. The absolute turning angles at these corners are the angles of the triangle formed by the three sites and therefore sum to $\pi$. This gives an $O(nk)$ bound on the number of vertices.

\medskip 
Lemma~\ref{lem:multilabel-complexity} is crucial to obtaining a data structure for rainbow intersection searching on unit disks without constructing the diagram itself. For a subset of colors, consider the region of points $x$ such that the unit disk $D(x)$ centered at $x$ intersects an input disk of each color in the subset. We construct the region for all colors by intersecting these regions in a balanced tree. The lemma bounds the total complexity of the intermediate regions at each level by $O(nk)$, enabling an $\tildeo(nk)$-time construction using output-sensitive intersections.
With point location, this yields the following rainbow intersection searching data structure for unit disks.

\begin{restatable}{lemma}{rainbowintersection}\label{cor:rainbow-intersection}
Given $n$ unit disks, each associated with a subset of $[k]$, we can construct a rainbow intersection searching data structure in $\tildeo(nk)$ expected time 
supporting $\tildeo(1)$ query time.
The size of the data structure is $\tildeo(nk)$.
\end{restatable}

\subparagraph{Contributions to distance-related problems in disk graphs.}
Tables~\ref{tab:diameter-bounds} and~\ref{tab:oracle-bounds} compare previous results and ours for exact diameter computation and exact distance oracles, respectively, on geometric intersection graphs. 
Combining the additively weighted FCVD construction of Lemma~\ref{lem:weighted-multicolored} with the framework of~\cite{chan2025truly} yields a truly subquadratic-time diameter algorithm for disk graphs, which already resolves the open problem posed in~\cite{chan2025truly}. For unit-disk graphs, the same approach gives an algorithm which is faster and simpler than the algorithm of~\cite{chan2025truly}; in fact, the running time for disk graphs already improves the running time for unit-disk graphs of~\cite{chan2025truly}.
Using the data structure in Lemma~\ref{cor:rainbow-intersection} improves the unit-disk running time further.

\begin{restatable}{theorem}{main}\label{thm:intro-diameter}
    Given a set $\mathcal D$ of $n$ disks of arbitrary radii in the plane,
    the diameter of the intersection graph of $\mathcal D$ can be computed in expected $\tildeo (n^{2-1/16})$ time. For unit disks, the expected time complexity improves to $\tildeo (n^{2-1/12})$.
\end{restatable}

The data structure for rainbow intersection searching based on Lemma~\ref{lem:weighted-multicolored}  also yields an exact distance oracle for disk graphs when combined with the framework of~\cite{chan2025truly}.
For disk graphs, the space bound stated in Theorem 1.5 of~\cite{chan2025truly} is smaller than ours, but the stated construction time is not truly subquadratic for disk graphs. Our oracle achieves truly subquadratic preprocessing time and space with polylogarithmic query time.

\begin{restatable}{theorem}{oracle}\label{thm:intro-oracle}
Given a set $\mathcal D$ of $n$ disks of arbitrary radii in the plane,
one can construct an exact distance oracle for their intersection graph in expected
$\tildeo(n^{2-1/24})$ time using $\tildeo(n^{2-1/24})$ space.
Each query takes deterministic $\tildeo(1)$ time.
\end{restatable}

\begin{table}[!t]
\caption{Best-known algorithms for the diameter problem for geometric intersection graphs.}
\label{tab:diameter-bounds}
\centering
\small
\begin{tabular*}{\linewidth}{@{}l@{\extracolsep{\fill}}ll@{}}
\toprule
Graph class & Diameter time & Reference \\
\midrule
Unit-disk & $\tildeo(n^{2-1/18+o(1)})$ & \cite{chan2025truly} \\
 & $\tildeo(n^{2-1/12})$ & Theorem~\ref{thm:intro-diameter} \\
\addlinespace[2pt]
Disk & $\tildeo(n^{2-1/16})$ & Theorem~\ref{thm:intro-diameter} \\
Square & $\tildeo(n^{2-1/12})$ & \cite{chan2025truly} \\
Unit-square & $\tildeo(n^{2-1/8+o(1)})$ & \cite{chan2025truly} \\
\bottomrule
\end{tabular*}
\end{table}

\begin{table}[!t]
\caption{Best-known exact distance oracles for geometric intersection graphs.}
\label{tab:oracle-bounds}
\centering
\small
\begin{tabular*}{\linewidth}{@{}l@{\extracolsep{\fill}}llll@{}}
\toprule
Graph class & Preprocessing time & Space & Query time & Reference \\
\midrule
Unit-disk & $\tildeo(n^{2-1/20})$ & $\tildeo(n^{2-1/20+o(1)})$ & $\tildeo(1)$ & \cite{chan2025truly} \\
Disk & $\tildeo(n^{3-1/17})$ & $\tildeo(n^{2-1/17})$ & $\tildeo(1)$ & \cite{chan2025truly} \\
 & $\tildeo(n^{2-1/24})$ & $\tildeo(n^{2-1/24})$ & $\tildeo(1)$ & Theorem~\ref{thm:intro-oracle} \\
Square & $\tildeo(n^{2-1/20})$ & $\tildeo(n^{2-1/20})$ & $\tildeo(1)$ & \cite{chan2025truly} \\
Unit-square & $\tildeo(n^{2-1/16+o(1)})$ & $\tildeo(n^{2-1/16+o(1)})$ & $\tildeo(1)$ & \cite{chan2025truly} \\
\bottomrule
\end{tabular*}
\end{table}

\subsection{Related work}
\label{sec:related-work}
We review the history and related work on the diameter problem and farthest-color Voronoi diagrams, two topics that have developed along separate lines.

\subparagraph*{Diameter.}
Under the Orthogonal Vectors Conjecture, no truly subquadratic-time algorithm computes the exact diameter of a sparse unweighted graph~\cite{abboud2016approximation,roditty2013fast}. For structured graph classes, exact diameter can be computed in truly subquadratic time, including for planar and minor-free graphs~\cite{cabello2018subquadratic,ducoffe2022diameter,gawrychowski2021voronoi}. For geometric intersection graphs,~\cite{chang2024diameterplusone} gave a truly subquadratic-time additive-one approximation for similar-size fat pseudodisk graphs. For arbitrary constant-complexity pseudodisks, de Berg, Jansen, and  Lamme~\cite{de2026single} gave a truly subquadratic-time additive-two approximation. See also~\cite{chan_et_al:LIPIcs.SoCG.2026.29,chan2026charting,duraj_et_al:LIPIcs.ESA.2024.51} for related results. 

\subparagraph*{Farthest-color Voronoi diagrams.}
All known results on farthest-color Voronoi diagrams in the literature 
focused on single-colored sites,
that is, each site in~$S$ is associated with a unique color from~$[k]$
and $S_1, S_2,\ldots, S_k$ form a disjoint partition of the set~$S$ of colored sites.
For $S$ being colored points,
Huttenlocher, Kedem, and Sharir~\cite{huttenlocher1993upper} proved that 
the complexity of the farthest-color Voronoi diagram of~$S$ is $O(kn\alpha(kn))$, 
which was later improved to $O(kn)$~\cite{abellanas2006farthest}.
The true worst-case complexity of the diagram for colored points~$S$
is recently known to be $\Theta(k(n-k+1))$~\cite{bae2025higher,mantas2025farthest}.
Its construction can be done in $O(kn \log n)$ time~\cite{huttenlocher1991upper,abellanas2006farthest}.

Some generalizations have also been studied:
line segment sites that are disjoint or not~\cite{huttenlocher1993upper,bae2014tight},
higher-order color Voronoi diagrams~\cite{bae2025higher} under various distance functions,
and an extension to the abstract Voronoi diagram setting~\cite{bae2026abstract}.
However, no such previous results immediately handle farthest-color Voronoi diagrams
of disks or weighted points, either single-colored or multicolored.

\section{Multicolored farthest-color Voronoi diagrams}
\label{sec:voronoi}

\begin{figure}[t]
\centering
\includegraphics[width=0.3\textwidth]{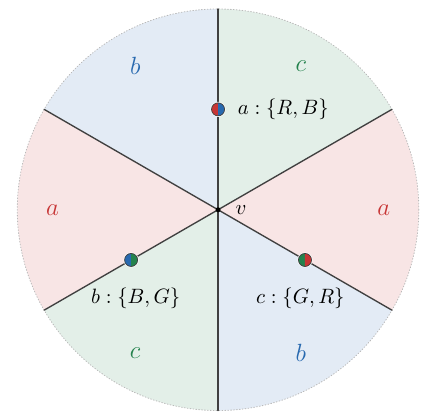}
\caption{A Voronoi vertex $v$ of degree six defined by the sites $a$, $b$, and $c$. Each site is associated with two colors: $L(a)=\{R,B\}$, $L(b)=\{B,G\}$, and $L(c)=\{G,R\}$.}
\label{fig:degree-six}
\end{figure}

In this section, we study the multicolored farthest-color Voronoi diagram and its application to rainbow intersection searching on disks.
Let $S$ be a collection of point sites and $[k]$ be the set of colors.
Each site $s\in S$ is associated with a weight $w(s)\ge0$ and a nonempty subset $L(s)\subseteq [k]$ of colors.
We assume that $S_i=\{s\in S:i\in L(s)\}$ is nonempty for every $i\in [k]$. 

Recall that the Voronoi region of site~$s\in S$
is the interior of the set of points $x\in\mathbb{R}^2$ such that $\|x-s\|-w(s)=d_i(x)=F(x)$ for some $i\in L(s)$, where
 $d_i(x)=\min_{s\in S_i}(\|x-s\|-w(s))$ and $F(x)=\max_{i\in[k]}d_i(x)$. 
The weighted multicolored farthest-color Voronoi diagram of $S$, denoted by $\textsf{FCVD}(S)$,
is the subdivision of the plane induced by these Voronoi regions,
consisting of \emph{faces}, \emph{edges}, and \emph{vertices}.
Each Voronoi region is not necessarily connected and may be split into several faces of $\textsf{FCVD}(S)$.
The \EMPH{owner} of a face of $\textsf{FCVD}(S)$ is defined as the site whose Voronoi region contains the face.
Each edge of $\textsf{FCVD}(S)$ is a connected portion of the bisector of two sites.

We make the general position assumption:
no four points of $S$ are equidistant from a point in the plane, and no three points of $S$ are colinear.
For each vertex $v$ of $\textsf{FCVD}(S)$, there are exactly three sites of weighted distance $F(v)$ from $v$.
We say that these three sites \EMPH{define} vertex~$v$.
The degree of each vertex $v$ of $\textsf{FCVD}(S)$ is between three and six. Figure~\ref{fig:degree-six} shows an example of a degree-six vertex. 
Indeed, each edge incident to $v$ is a portion of the bisector of two of the three sites defining $v$, 
and each of the three weighted bisectors contains at most two incident edges.  
The \emph{complexity} of $\textsf{FCVD}(S)$ is the total number of its faces, edges, and vertices of $\textsf{FCVD}(S)$.

\subsection{Additively-weighted multicolored FCVD}
\label{sec:rainbow-general}
In this subsection, we prove Lemma~\ref{lem:weighted-multicolored}.

\weightedmulticolored*

We first consider the single-colored case,
so suppose $|L(s)| = 1$ for every $s\in S$.
Huttenlocher, Kedem, and Sharir~\cite{huttenlocher1993upper} studied the unweighted case, 
where $w(s) = 0$ for all $s\in S$, and their analysis was improved in~\cite{abellanas2006farthest,bae2014tight},
concluding the $O(nk)$ complexity bound and an $O(nk \log n)$-time construction algorithm.
Here, we extend these approaches to the weighted point sites and establish the following weighted counterpart.

\begin{restatable}{lemma}{wvd}\label{lem:weighted-vd}
Let $S$ be a set of $n$ point sites, each associated with exactly one of $k$ colors and 
nonnegative weights $w(s)\ge 0$. 
The additively weighted farthest-color Voronoi diagram of $S$ has
complexity $O(nk)$ and can be constructed in $\tildeo(nk)$ time and space.
\end{restatable}

\begin{proof}
For any subset $S'\subseteq S$, let $\textsf{VD}(S')$ be the nearest-site Voronoi diagram of weighted sites~$S'$ and $\textsf{VR}(s,S')$ be the region of $s$ in~$\textsf{VD}(S')$, that is,
\[
\textsf{VR}(s,S')=\{x\in\mathbb{R}^2\colon \|x-s\|-w(s)<\|x-s'\|-w(s')\text{ for }s'\in S'\setminus\{s\}\}.
\]
Let $\textsf{FCVR}(s,S)$ denote the Voronoi region of $s\in S$ in the additively weighted farthest-color Voronoi diagram $\textsf{FCVD}(S)$. The key observations from~\cite{huttenlocher1993upper,abellanas2006farthest,bae2014tight}, which still hold for the weighted case, are summarized as follows. Let $s\in S_i\subseteq S$ be a site whose color is $i\in[k]$.

\begin{enumerate}[(i)]
\item $\textsf{VR}(s,S_i)$ is star-shaped around $s$, and so is $\textsf{VR}(s,S_i\cup S_j)$ for $j\ne i$.
\item $\textsf{FCVR}(s,S)=\textsf{VR}(s,S_i)\setminus\bigcup_{j\ne i}\textsf{VR}(s,S_i\cup S_j)$.
\item Two unbounded edges incident to an unbounded face of $\textsf{FCVR}(s,S)$ are pieces of unbounded edges on the boundary of $\textsf{VR}(s,S_i)$ or $\textsf{VR}(s,S_i\cup S_j)$ for some $j$.
\item For each bounded face of $\textsf{FCVR}(s,S)$, its boundary contains pieces of edges on the boundary of $\textsf{VR}(s,S_i)$ whose endpoints are vertices on the boundary of $\textsf{VR}(s,S_i)$ or $\textsf{VR}(s,S_i\cup S_j)$ for some $j$.
\end{enumerate}

The only difference from the unweighted case is that the edges are hyperbolic arcs, in general. Observation~(i) is a well-known fact on the regions of additively weighted Voronoi diagrams. Observation~(ii) follows from the definition of $\textsf{FCVR}(s,S)$. Observations~(iii) and~(iv) follow from Observation~(ii).

First, we prove the complexity bound, following the approach of Bae~\cite{bae2014tight}. Since each vertex of $\textsf{FCVD}(S)$ has degree at least three, Euler's formula implies that it suffices to bound the number of faces by $O(nk)$. By Observation~(iii), the number of unbounded faces of $\textsf{FCVD}(S)$ is at most twice the total number of unbounded edges in $\textsf{VD}(S_i)$ and $\textsf{VD}(S_i\cup S_j)$ for all $1\le i<j\le k$, as each unbounded edge is incident to two faces. Similarly, Observation~(iv) implies that the number of bounded faces of $\textsf{FCVD}(S)$ is at most three times the total number of vertices in $\textsf{VD}(S_i)$ and $\textsf{VD}(S_i\cup S_j)$ for all $1\le i<j\le k$. Thus, the number of faces is bounded by the total complexity of these Voronoi diagrams. Since $\sum_i|S_i|=n$ and
\[
\sum_{1\le i<j\le k}(|S_i|+|S_j|)=(k-1)n,
\]
the number of faces of $\textsf{FCVD}(S)$ is $O(nk)$, as the complexity of the additively weighted Voronoi diagram $\textsf{VD}(S')$ is $O(|S'|)$.

Next, we describe a construction algorithm that computes $\textsf{FCVD}(S)$ in $\tildeo(nk)$ time. Our algorithm is almost identical to that of Huttenlocher, Kedem, and Sharir~\cite{huttenlocher1993upper}:

\begin{enumerate}[(1)]
\item Compute $\textsf{VD}(S_i)$ for $i\in[k]$ and $\textsf{VD}(S_i\cup S_j)$ for $1\le i<j\le k$.
\item For each $s\in S$, compute the boundary of $\textsf{FCVR}(s,S)$.
\end{enumerate}

The first step can be done in $O(kn\log n)$ time. The second step for each $s\in S_i$ is done using Observation~(ii). Let $U_s:=\bigcup_{j\ne i}\textsf{VR}(s,S_i\cup S_j)$. The boundary of $\textsf{FCVR}(s,S)$ is obtained by intersecting the boundaries of $\textsf{VR}(s,S_i)$ and $U_s$ once we compute $U_s$. Since $\textsf{VR}(s,S_i\cup S_j)$ is star-shaped around $s$ by Observation~(i), the boundary of $U_s$ can be obtained using an algorithm for computing the upper envelope of curve segments, such as Hershberger's algorithm~\cite{hershberger1989upper}. The boundary of each $\textsf{VR}(s,S_i\cup S_j)$ consists of hyperbolic segments, any two of which can cross at most twice. Hershberger's algorithm takes $O(c_s\alpha(c_s)\log c_s)$ time to find the boundary of $U_s$, where $c_s$ denotes the total number of segments on the boundaries of $\textsf{VR}(s,S_i\cup S_j)$ for $j\ne i$. Hence, the cost of computing $U_s$ for all $s\in S$ is bounded by
\[
\sum_{s\in S}O(c_s\alpha(c_s)\log c_s)=O(kn\alpha(n)\log n),
\]
since $\sum_s c_s$ counts the edges in $\textsf{VD}(S_i\cup S_j)$ exactly twice. Finally, we intersect $\textsf{VR}(s,S_i)$ and $U_s$ to obtain the boundary of $\textsf{FCVR}(s,S)$, in additional time linear in the complexity of $\textsf{FCVD}(S)$.
\end{proof}

We then complete the proof of Lemma~\ref{lem:weighted-multicolored}.
\begin{proof}[Proof of Lemma~\ref{lem:weighted-multicolored}]
We replace each site $s\in S$ by $|L(s)|$ copies of the same point with the same weight,
one assigned each of the colors~$L(s)$ of~$s$. 
For each color~$i\in [k]$, 
its copies therefore give exactly the original function~$d_i$, 
and hence preserve~$F$.
The resulting collection~$S'$ has $\sum_{s\in S}|L(s)| \leq nk$ sites, 
each associated with exactly one color. 
The lemma directly follows by applying Lemma~\ref{lem:weighted-vd} on~$S'$.
Those identical sites, which cause high degeneracy, 
can be handled by a standard symbolic perturbation.
\end{proof}

\subsection{Unweighted multicolored FCVD for rainbow intersection searching}
\label{sec:rainbow-unit}\label{apd:multicolored-complexity}

In this subsection, we first show that the unweighted multicolored FCVD has complexity of $O(nk)$ in Section~\ref{sec:comb-unweighted}.
This proof does not yield an efficient construction algorithm for the diagram. 
Instead of computing the diagram itself, we construct
a data structure for rainbow intersection searching directly
in Section~\ref{sec:rainbow-unit-search}.

\subsubsection{Combinatorial complexity of the unweighted multicolored FCVD}\label{sec:comb-unweighted}
In this section, we prove Lemma~\ref{lem:multilabel-complexity}: the complexity of $\textsf{FCVD}(S)$ is $O(kn)$ for a set $S$ of $n$ unweighted point sites. 
For this, we mainly focus on showing that the number of vertices 
of $\textsf{FCVD}(S)$ is $O(kn)$. 
The diagram can be seen as a plane graph such that every face is bounded by at least three edges after removing infinite edges. 
If every edge of the diagram is a line segment or a ray, Euler's formula implies the claimed complexity of $\textsf{FCVD}(S)$ 
since every vertex has degree at most six. We then separately show that there are $O(kn)$ edges which are lines at the end of the proof, which completes the proof of Lemma~\ref{lem:multilabel-complexity}.

\multicoloredcomplexity*

For each site $p$ and color $i$, we consider the Voronoi cell of $p$,
denoted by $C_{p,i}$, in the ordinary nearest-site diagram of $S_i\cup\{p\}$. Equivalently, $C_{p,i}=\{x\in\mathbb{R}^2 :\|x-p\|\le d_i(x)\}=\bigcap_{q\in S_i}\{x\in\mathbb{R}^2:\|x-p\|\le\|x-q\|\}$. Clearly, $C_{p,i}$ is convex and contains $p$ in its interior. 
We now form two unions of these cells: one over all colors and the other over colors not associated with $p$. That is, we have 
\[
  U_p^{\mathrm{all}}=\bigcup_{i\in [k]} C_{p,i},\qquad
  U_p^{\mathrm{miss}}=\bigcup_{i:\,p\notin S_i} C_{p,i}.
\]

\subparagraph{Proof strategy using turning angles.}
Although these unions may have many corners, we show that 
the sum of the absolute turning angles along the boundary of each union is $O(k)$ in Lemma~\ref{lem:union-boundary-turn}.
The \EMPH{turning angle} at a corner $v$ of a (possibly unbounded) polygon $P$
is defined as $\pi-\theta$, and the \EMPH{absolute turning angle} is defined as $|\pi-\theta|$, where 
$\theta$ is the interior angle of $P$ at $v$.
Equivalently, when traversing the boundary of $P$ with the interior of $P$ on the left, the turning angle is the signed change in direction at $v$, with counterclockwise turns positive.

We then use the following charging scheme.
For each vertex $v$ of $\textsf{FCVD}(S)$,
consider the triangle $\triangle_v$ formed by the three sites defining $v$. For each corner $p$ of $\triangle_v$, 
we charge its interior angle to 
the absolute turning angle at $v$ along either $U_p^\text{all}$ or $U_p^\text{miss}$. 
Then each absolute angle of the unions is charged at most once.
Clearly, the total angle charged by all vertices is 
$\pi$ times the number of vertices of $\textsf{FCVD}(S)$. 
We will see that this, together with Lemma~\ref{lem:union-boundary-turn} gives the $O(nk)$ bound on the number of vertices.

\begin{figure}[t]
    \centering
    \includegraphics[width=0.8\textwidth]{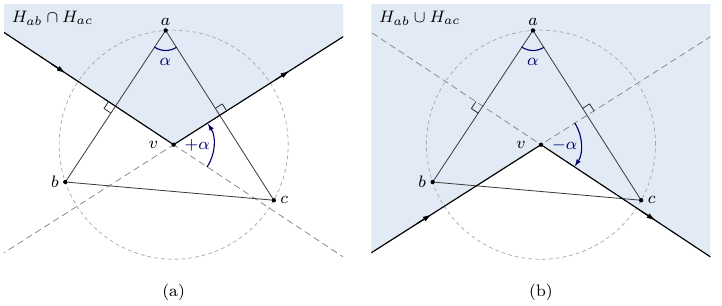}
    \caption{The interior angle $\alpha$ of $\triangle abc$ at $a$
    equals the absolute turning angle at $v$ of both
    (a) $H_{ab}\cap H_{ac}$ and (b) $H_{ab}\cup H_{ac}$,
    where $v$ is the circumcenter of $a$, $b$, and $c$.
    Traversing the boundary with the interior on the left,
    the turn at $v$ is $+\alpha$ in (a) and $-\alpha$ in (b).}
    \label{fig:turning-angles}
\end{figure}

\begin{lemma}\label{lem:union-boundary-turn}
Let $P_1,\ldots,P_t$ be (possibly unbounded) convex polygons containing a common interior point.
The total absolute turning angle at the corners of their union is at most $4\pi t$.
\end{lemma}
\begin{proof}
We may assume that every polygon is bounded. If this is not the case, we simply take the intersection of an unbounded polygon and a sufficiently large box. This preserves the turns at the corners.
Let $U$ be the union of $P_1,\ldots,P_t$.

The turning angle at a corner of $U$ is either positive or negative. A convex corner of $U$ has a positive turning angle, and a reflex corner of $U$ has a negative turning angle. 
Let $\theta^+$ be the sum of the absolute turning angles at the convex corners  along $U$, and let $\theta^-$ be the sum of the absolute turning angles at the reflex corners along $U$. Note that the total absolute turning angle of $U$ is $\theta^++\theta^-$.
Thus our goal is to show that $\theta^++\theta^- \leq 4\pi t$.
For this, we use the following observation obtained from
elementary Euclidean geometry: 
the sum of the total turning angles of the corners of any polygon is $2\pi$.

First, this geometric observation immediately implies that
$\theta^+-\theta^-= 2\pi$, and thus $\theta^++\theta^-=2\theta^+-2\pi$.
Therefore, it suffices to show that $\theta^+$ is at most $2\pi t$. This holds since 
a convex corner $v$ of $U$ is a convex corner 
of some input polygon $P_i$%
, with a turning angle no greater than that of $P_i$ at $v$.
Thus 
$\theta^+$ is at most the total turning angle of all the polygons $P_1,\ldots,P_t$, which is at most $2\pi t$.
\end{proof}

\subparagraph{Charging scheme.}
Let $v$ be a vertex of $\textsf{FCVD}(S)$, and let $\triangle_v$ be the triangle formed by the three sites defining $v$, say $a, b$ and $c$. 
For two points $p$ and  $q$, let $H_{pq}=\{x\in\mathbb{R}^2 : \|x-p\| \leq \|x-q\|\}$.
For two polygons $P_1$ and $P_2$,
we say that $P_1$ coincides \EMPH{locally at $v$} with $P_2$ if there is a small ball $N(v)$ centered at  $v$ with $P_1\cap N(v)=P_2\cap N(v)$.
For each corner $a$ of $\triangle_v$, 
we charge its interior angle to 
the absolute turning angle at $v$ along either $U_a^\text{all}$ or $U_a^\text{miss}$.
Observe that the interior angle of $\triangle_v$ at $a$
equals the absolute turning angle at $v$ of both
$H_{ab}\cap H_{ac}$ and $H_{ab}\cup H_{ac}$;
See~Figure~\ref{fig:turning-angles}.
Thus it suffices to prove the following lemma.

\begin{lemma}
    One of $U_a^{\mathrm{all}}$ and $U_a^{\mathrm{miss}}$ coincides locally at $v$ with $H_{ab}\cap H_{ac}$ or $H_{ab}\cup H_{ac}$.
\end{lemma}
\begin{proof}
Although $U_a^{\mathrm{all}}$ (and $U_a^{\mathrm{miss}}$) is the union of $C_{a,i}$ for all colors $i$ (or all colors $i\notin L(a)$), 
their local structure near $v$ can be described using the bisectors of $a,b$ and $c$. 
More specifically, if a color $j$ has a site $s$ in the interior of the circle through $a,b,c$, then $C_{a,j}$ does not intersect a sufficiently small neighborhood of $v$. For each remaining color $i$, which we call \EMPH{active} at $v$, the sites of $S_i$ nearest to $v$ are precisely those in $T_i:=S_i\cap\{a,b,c\}$. Therefore, $C_{a,i}$ coincides locally at $v$ with the set $\{x\in\mathbb{R}^2 : \|x-a\|\leq\|x-q\|\text{ for all }q\in T_i\}$. 
Consequently, both $U_a^{\mathrm{all}}$ and $U_a^{\mathrm{miss}}$ can be expressed locally at $v$ as unions of sets from $\{\mathbb{R}^2, H_{ab}, H_{ac}, H_{ab}\cap H_{ac}\}$.
Figure~\ref{fig:cell-unions} illustrates why we need to
consider $U_a^{\mathrm{miss}}$ in addition to $U_a^{\mathrm{all}}$.

\begin{figure}[t]
    \centering
    \includegraphics[width=\linewidth]{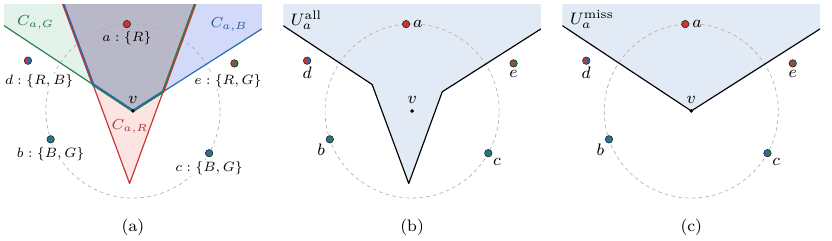}
    \caption{(a) The cells $C_{a,R}$, $C_{a,B}$, and $C_{a,G}$ for a site $a$ with $L(a)=\{R\}$.
    (b) The set $U_a^{\mathrm{all}}$ is the union of all three cells $C_{a,R}$, $C_{a,B}$, and $C_{a,G}$ .
    (c) The set $U_a^{\mathrm{miss}}$ is the union of
    $C_{a,B}$, and $C_{a,G}$.
    }
    \label{fig:cell-unions}
\end{figure}

We could prove the lemma by examining all possible combinations of distinct $T_i$ as the number of such combinations is a constant. Instead, we show that it suffices to consider the inclusion-minimal sets $T_i$ for active colors $i$. %
For two active colors $i,j$ with $T_j\subseteq T_i$, we have
$d_i(x)\le d_j(x)$ for every point $x\in\mathbb{R}^2$ in a sufficiently small neighborhood of $v$.
Thus color $i$ can be ignored when determining $F(x)$.
Since $C_{a,i}=\{x:\|x-a\|\le d_i(x)\}$, this implies 
$C_{a,i}$ is contained in $C_{a,j}$ locally at $v$.
Thus $C_{a,i}$ can be ignored when forming $U_a^{\mathrm{all}}$.
The same holds for $U_a^{\mathrm{miss}}$:
the only concern would be that $a\notin S_i$
but $a\in S_j$, which contradicts $T_j\subseteq T_i$.
Therefore, we need only consider the distinct inclusion-minimal
sets among the sets $T_i$ for all active colors $i$.

There are nine combinations of the inclusion-minimal sets $T_i$ without relabeling the sites, which we examine below.
By Claim~\ref{claim:union}, the union of the inclusion-minimal sets $T_i$ is $\{a,b,c\}$. 
If $\{a,b,c\}$ is a minimal set, it is a unique minimal set.
If a singleton, say $\{a\}$, is a minimal set, the
remaining minimal sets are either $\{b,c\}$ or
$\{b\}$ and $\{c\}$.
Otherwise, all minimal sets have size two, and there
must be two or three distinct pairs. 

\begin{claim}\label{claim:union}
    The union of the inclusion-minimal sets is $\{a,b,c\}$.
\end{claim}
\begin{proof}
Without loss of generality, assume that no inclusion-minimal set contains $c$.
Observe that each of $a,b,c$ is the owner of some face incident to $v$.
Otherwise, there are at most two distinct owners of the faces incident to $v$.
Then all edges incident to $v$ lie on the bisector of these two sites, and hence the degree of $v$ is at most two.
This contradicts the fact that every vertex of $\textsf{FCVD}(S)$ has degree at least three.

Consider a point $x$ in a face with owner $c$ sufficiently close to $v$ such that the distances from $x$ to $a,b,c$ are pairwise distinct.
By definition, $c$ is the nearest site to $x$ of some active color $i$ that is a farthest color from $x$.
Let $T_j$ be an inclusion-minimal set contained in $T_i$.
If $T_j$ does not contain $c$, then every site in $T_j$ is farther from $x$ than $c$ since $T_j \subseteq T_i$.
Thus, the distance from $x$ to color $j$ is greater than the distance from $x$ to color $i$, contradicting that $i$ is a farthest color from $x$.
Therefore, $T_j$ must contain $c$, contradicting our assumption.
\end{proof}

We analyze all the cases in the following table, which shows that 
the lemma holds for all the cases.  Here, $X\simeq_v Y$ means that $X$ and $Y$ coincide locally at $v$.

\begin{center}
\small
\setlength{\tabcolsep}{5pt}
\renewcommand{\arraystretch}{1.35}
\begin{tabular}{@{}ll@{\hspace{1em}}|@{\hspace{1em}}ll@{}}
\hline
Minimal sets $T_i$ & Local structure at $v$ & Minimal sets $T_i$ & Local structure at $v$ \\
\hline
$\{a,b,c\}$ & $U_a^{\mathrm{all}}\simeq_v H_{ab}\cap H_{ac}$ & $\{a,b\},\{b,c\}$ & $U_a^{\mathrm{miss}}\simeq_v H_{ab}\cap H_{ac}$ \\
$\{a\},\{b\},\{c\}$ & $U_a^{\mathrm{miss}}\simeq_v H_{ab}\cup H_{ac}$ & $\{a,b\},\{a,c\}$ & $U_a^{\mathrm{all}}\simeq_v H_{ab}\cup H_{ac}$ \\
$\{a\},\{b,c\}$ & $U_a^{\mathrm{miss}}\simeq_v H_{ab}\cap H_{ac}$ & $\{a,c\},\{b,c\}$ & $U_a^{\mathrm{miss}}\simeq_v H_{ab}\cap H_{ac}$ \\
$\{b\},\{a,c\}$ & $U_a^{\mathrm{all}}\simeq_v H_{ab}\cup H_{ac}$ & $\{a,b\},\{a,c\},\{b,c\}$ & $U_a^{\mathrm{all}}\simeq_v H_{ab}\cup H_{ac}$ \\
$\{c\},\{a,b\}$ & $U_a^{\mathrm{all}}\simeq_v H_{ab}\cup H_{ac}$ & & \\
\hline
\end{tabular}
\end{center}

Each case can be verified from the local descriptions of the cells.   For example, consider the case with minimal sets $\{a,b\}$ and $\{b,c\}$. For every active color $j$ with $a\notin S_j$, the set $T_j$ contains an inclusion-minimal set and does not contain $a$; hence $T_j=\{b,c\}$. Every such color $j$ satisfies $C_{a,j}\simeq_v H_{ab}\cap H_{ac}$, and at least one such color exists because $\{b,c\}$ is a minimal set. Since inactive colors contribute no cells near $v$, it follows that $U_a^{\mathrm{miss}}\simeq_v H_{ab}\cap H_{ac}$.
Similarly, all the other cases can be verified, and this concludes the proof.
\end{proof}

Now we finally complete the proof of Lemma~\ref{lem:multilabel-complexity}. 
\begin{proof}[Proof of Lemma~\ref{lem:multilabel-complexity}]
For each vertex $v$ of $\textsf{FCVD}(S)$, consider the triangle $\triangle_v$ formed by the three sites defining $v$. For each corner $p$ of $\triangle_v$, we charge its interior angle to the absolute turning angle at $v$ along either $U_p^{\mathrm{all}}$ or $U_p^{\mathrm{miss}}$, as guaranteed by the preceding lemma. Each absolute turning angle of these unions is charged at most once: distinct vertices give charges at distinct points, and each site appears only once in $\triangle_v$. Clearly, the total angle charged by all vertices is $\pi$ times the number of vertices of $\textsf{FCVD}(S)$.
For each site $p$, both $U_p^{\mathrm{all}}$ and
$U_p^{\mathrm{miss}}$ are unions of at most $k$
convex cells. By Lemma~\ref{lem:union-boundary-turn},
their total absolute turning angle is at most $8\pi k$.
Summing over all $n$ sites, we obtain $\pi v_{\mathrm{fin}}\le 8\pi kn$,
where $v_{\mathrm{fin}}$ denotes the number of
vertices. Thus $v_{\mathrm{fin}}\le 8kn$.

Each edge with exactly one endpoint is counted once in the sum
of the vertex degrees. Since every vertex has degree at most six,
there are at most $6v_{\mathrm{fin}}$ such edges, which is $O(kn)$.
Next, consider the edges that are lines.
These lines are pairwise parallel.
By the general position assumption, the pairs of sites defining 
these lines are pairwise disjoint.
Since each complete line requires two distinct sites, 
there are at most $\lfloor n/2 \rfloor$ such edges.
Thus the total number of unbounded edges is $O(kn)$,
and therefore, the lemma holds.
\end{proof}

\subsubsection{Rainbow intersection searching for unit disks}\label{sec:rainbow-unit-search}
In this subsection, we construct a data structure for rainbow intersection searching for unit disks
as stated in the following lemma:  Given a set $\mathcal D$ of unit disks, each associated with a subset of colors from $[k]$, the goal is to preprocess $\mathcal D$ so that, given a query unit disk $Q$, we can decide whether $Q$ intersects at least one input disk of each color in $[k]$. 
Recall that we use the general position assumption: no four centers of the disks of $\mathcal D$ are cocircular, and no three centers of the disks of $\mathcal D$ are colinear.

\rainbowintersection*

Our strategy is to compute the set $R$ such that
the center of a query disk is contained in $R$
if and only if $Q$ intersects at least one input disk of each color in $[k]$.
We show that the complexity of $R$ is $O(kn)$ by Lemma~\ref{lem:multilabel-complexity}, and it can be computed in $\tildeo (kn)$ in an output-sensitive way. 
Two unit disks intersect if and only if the distance between their centers is at most $2$. 
Let $R_i$ be the union of radius-2 disks centered at the centers of the disks of $\mathcal D$ associated with color $i$. 
For any nonempty set $A \subseteq [k]$ of colors, 
$R_A = \bigcap_{i\in A} R_i$. 
Thus, $R_{[k]}$ is the desired set:
to answer a rainbow intersection query, it suffices to determine whether the center of the query disk lies in $R_{[k]}$. 

We can construct $R_{[k]}$ by starting with the regions $R_i$ for individual colors and repeatedly taking their intersections. 
This works because
$R_{A_1 \cup A_2} = R_{A_1} \cap R_{A_2}$
for any two nonempty sets $A_1$ and $A_2$ of colors. 
To do this efficiently, we first analyze the complexity of the intermediate regions $R_A$. 
We define the complexity of a region as the total number of its boundary arcs, vertices, faces, and isolated points.

\begin{restatable}{lemma}{regioncomplexity}\label{lem:region-complexity}
For any nonempty set $A \subseteq [k]$ of colors, the complexity of $R_A$ is $O(n|A|)$.
\end{restatable}

\begin{proof}
Consider the unweighted farthest-color Voronoi diagram $\textsf{FCVD}_A(\mathcal D)$ of the centers of the disks of $\mathcal D$ obtained by restricting the color set of each site to the colors in $A$ and removing sites with no remaining colors. By Lemma~\ref{lem:multilabel-complexity}, the complexity of $\textsf{FCVD}_A(\mathcal D)$ is $O(n|A|)$.
Then consider the \EMPH{overlay} $\mathcal O_A$ between $\textsf{FCVD}_A(\mathcal D)$ and $R_A$.
More specifically, let $B_s$ denote the radius-2 disk centered at a site $s$. Then
$\mathcal O_A$ is the subdivision obtained by adding the arcs of the circle $\partial B_s$ within each face $f$ with owner $s$ and splitting the existing edges at the points where the circle meets the boundary of $f$.

We claim that the complexity of $\mathcal O_A$ is $O(n|A|)$.
Each edge of $\textsf{FCVD}_A(\mathcal D)$ lies on a straight line and is incident to at most two faces. Since a line and a circle intersect at most twice, each edge gives rise to a constant number of intersection points. The number of arcs added to each face is at most the number of such intersection points on its boundary plus one, where the additional one accounts for the case in which the entire circle lies in the interior of the face. Thus, the total number of additional vertices and edges is $O(n|A|)$. By adding an artificial vertex to each circle without vertices and Euler's formula, the complexity of the resulting subdivision is also $O(n|A|)$.

This claim implies that the complexity of $R_A$ is $O(n|A|)$.
The region $R_A$ can be represented as the union of some faces, edges, and vertices of $\mathcal O_A$. In particular, every isolated point of $R_A$ is a vertex of the subdivision. Therefore, the complexity of $R_A$ is bounded by the complexity of the subdivision, which is $O(n|A|)$.
\end{proof}

To construct $R_{[k]}$ efficiently, we use a balanced binary tree whose leaves correspond to the $k$ colors. Each leaf stores the region $R_i$ of its corresponding color, and at each internal node, we compute the intersection of the regions of its two children. By proceeding in a bottom-up manner, we obtain $R_{[k]}$ at the root.

We compute the intersection of two regions by overlaying their boundaries and selecting the parts contained in both regions. The following lemma shows that the time required for this computation is bounded in terms of the complexities of the input regions and their intersection.

\begin{restatable}{lemma}{rainbowregionintersection}\label{lem:rainbow-region-intersection}
Let $X$ and $Y$ be regions obtained by unions and intersections of radius-$2$ disks. We can construct $X \cap Y$ in
$
    \widetilde{O}\big(
        \operatorname{comp}(X)
        + \operatorname{comp}(Y)
        + \operatorname{comp}(X \cap Y)
    \big)
$
time and space, where $\operatorname{comp}(\cdot)$ denotes the complexity of a region. 
\end{restatable}

\begin{proof}
Let $Z=X\cap Y$.
If either input is empty, we return the empty region.
We first compute the overlay of $X$ and $Y$,
and then among the faces and isolated vertices of the overlay, we take the union of faces and isolated vertices contained in both $X$ and $Y$.

\subparagraph{Computing the overlay.}
The overlay of two subdivisions induced by arbitrary $x$-monotone curves can be computed in time near-linear in the output size~\cite{eigenwillig2006exact}.
The subdivisions $X$ and $Y$ consist of circular arcs, which are not necessarily $x$-monotone. To apply the algorithm of~\cite{eigenwillig2006exact}, we split 
the boundary arcs of $X$ and $Y$ into $x$-monotone arcs and represent
their isolated points as vertices. This does not increase the complexities of the subdivisions asymptotically.

\begin{claim}\label{lem:overlay-complexity}
    The complexity of the overlay is linear in the complexities of $X, Y$ and $Z$.
\end{claim}
\begin{proof}
We first analyze the number of vertices of the overlay.
A vertex $v$ of the overlay that does not appear in $X$ or $Y$
is the intersection point of two boundary arcs of $X$ and $Y$.
When two such arcs are tangent, their tangency point is an isolated
point of $Z$, since the disks have the same radius and the interior
of each region lies on the inside of its supporting disk.
Therefore, $v$ is a vertex of $Z$ in any case, and thus 
there are $O(\operatorname{comp}(Z))$ newly created vertices,
and the total number of vertices of the overlay is
$O(\operatorname{comp}(X)+\operatorname{comp}(Y)+\operatorname{comp}(Z))$.

We next analyze the number of edges and faces of the overlay.
The edges of the overlay are obtained by splitting the edges of
$X$ and $Y$ at the overlay vertices.
Since each vertex splits at most one edge of $X$ and one edge of $Y$,
the number of overlay edges is linear in the total number of
input edges and overlay vertices.
By Euler's formula, the number of faces satisfies the same bound.
Therefore, the complexity of the overlay is
$O(\operatorname{comp}(X)+\operatorname{comp}(Y)+\operatorname{comp}(Z))$.
\end{proof}

\subparagraph{Extracting the intersection.}
We construct $Z$ by selecting the parts of the overlay contained in both $X$ and $Y$. 
Starting from the unbounded face, which lies outside both $X$ and $Y$,
we label all faces by toggling the membership mark of each region
whenever we cross an edge on its boundary.
Since each region is closed, its boundary edges, their endpoints,
and its isolated points belong to the region.
The remaining edges and vertices inherit their membership from
an incident face, or from the surrounding face for an isolated vertex.

Using these membership marks, we select the faces, edges,
and vertices contained in both regions.
Every selected edge is incident to a selected face, since
along any shared boundary arc, both regions lie locally
on the inside of the same disk.
Thus, we retain selected vertices not incident to any selected face
as isolated points.
Finally, we merge consecutive arcs on the same circle across
redundant vertices to obtain the boundary representation of $Z$.

Since each feature and incidence of the overlay is processed
only $O(1)$ times, this procedure takes time and space linear
in the complexity of the overlay.
Together with Claim~\ref{lem:overlay-complexity} and the time bound for computing the overlay,
$Z$ can be constructed in
$\widetilde{O}(\operatorname{comp}(X)+\operatorname{comp}(Y)
+\operatorname{comp}(Z))$ time and space.
\end{proof}

\subparagraph*{Construction time analysis.}
We first construct the region $R_i$ for each leaf. To do this, we construct the ordinary nearest-site Voronoi diagram of $S_i$, clip the Voronoi cell of each site $s$ with the radius-2 disk $B_s$ centered at $s$, and obtain the boundary of their union. This takes $\widetilde{O}(|S_i|)$ time for each color $i$, so the total construction time over all leaves is $\widetilde{O}(kn)$.

At a fixed depth of the tree, let $A_v$ be the set of colors corresponding to a node $v$. Since the color sets of the nodes at the same depth are pairwise disjoint, by Lemma~\ref{lem:region-complexity}, we have
$$
    \sum_v \operatorname{comp}(R_{A_v})
    = O\left(n\sum_v |A_v|\right)
    = O(kn).
$$

By Lemma~\ref{lem:rainbow-region-intersection}, the cost of each merge is bounded, up to polylog factors, by the sum of the complexities of the regions stored at the node and its two children. Each region is constructed once and used at most once in the merge at its parent. Since the tree has $O(k)$ nodes and $O(\log k)$ levels, the total construction time and space are $\widetilde{O}(kn)$. 
We then construct a point-location data structure on $R_{[k]}$
in $\tildeo(kn)$ time~\cite{HEMMER2016110},
and this proves Lemma~\ref{cor:rainbow-intersection}.

\newcommand{\IntervalCoveringProblem}{%
\begin{problembox}[title={Problem: Interval covering problem}]
\begin{problemio}
  \item[Input:] A set $\mathcal D$ of disks in the plane, where each disk $D$ is associated with an~interval~$I_D$.

  \item[Goal:] For each query disk $Q$ and an interval $I$, check if the union of the intervals of the disks of $\mathcal D$ intersecting $Q$ covers $I$. 
\end{problemio}
\end{problembox}%
}

\section{Applications}\label{sec:applications}
To compute the diameter of a disk graph $G$ represented by a set $\mathcal D$ of $n$ disks,
we combine the data structures in Section~\ref{sec:voronoi}
with the framework for square graphs in~\cite{chan2025truly}. The same framework also yields an exact distance oracle. The running-time analyses, however, must be adapted to account for the running times of our data structures. Appendix~\ref{sec:framework} describes the algorithmic ingredients. Appendices~\ref{sec:diam_DG} and~\ref{sec:distance_DG} give the detailed algorithms and their analyses. 

\subparagraph*{Reduction to offline interval searching.}
The algorithm first computes a low-diameter decomposition (\EMPH{LDD})
of $G$ in $\widetilde O(n)$ time, that is, a partition of the vertex set into pieces, each
with strong diameter at most $\Delta$, such that the total number
of boundary vertices (vertices adjacent to vertices in other pieces)
is $\widetilde O(n/\Delta)$. 
We then compute the distances from each boundary vertex to all
vertices of $G$ in $\widetilde O(n^2/\Delta)$ total time. 

Let $P$ be a piece of the LDD $\mathcal L$. 
For each vertex $s\in P$, our goal is to compute $\ecc(s)$.
For this, we want to compute $B_r(s)$ for all vertices $s\in P$, where $B_r(s):=\{v\in V \mid d(s,v)\leq r\}$, by increasing $r$ from $1$ to $n$.
Then $\ecc(s)$ is the smallest value of $r$ with $B_r(s)= V$. 
However, computing $B_r(s)$ for every vertex $s$ and every radius $r\in\{1,\ldots,n\}$ requires handling $\Theta(n^2)$ neighborhood balls in total.
To resolve this, the algorithm in~\cite{chan2025truly} uses the following two ideas.

\begin{itemize}
    \item First, there is an ordering $\lambda$ of the vertices of $G$ such that each ball $B_r(s)$ can be represented as a union of disjoint intervals in $\lambda$.
    Let $\mathcal R$ be a collection of $m$ balls, and let $\textsf{Rep}_\lambda(R)$ denote the set of intervals representing $R\in\mathcal R$.
    For a parameter $\rho$, the ordering $\lambda$ of $V$ can be chosen so that $\sum_{R\in\mathcal R} |\textsf{Rep}_\lambda(R)|=\tildeo(mn/\rho+m\rho^{3})$. 
    However, in this case, $m$ can be quadratic, which makes the bound too large. This motivates the second idea.
    
    \item Second, we consider only $O(\Delta)$ different values $r$ instead of computing $B_r(s)$ for all possible values $r$. 
    For each piece $P$, we choose an arbitrary boundary vertex $s_P\in\partial P$. Let $R_P$ be the set of vertices $v\in V(G)$ with $d(v,s_P)\geq \ecc(s_P)-2\Delta$.
    Then the farthest vertex of every vertex of $P$ is contained in $R_P$.
    Moreover, for any vertex $v$ in $R_P$ and any vertex $s$ in $P$, we have $d_G(s,v)\in [\ecc(s_P)-3\Delta,\ecc(s_P)+\Delta]$ by the triangle inequality. 
    We let $\widehat B_r(s) = B_r(s)\cap R_P$, and we call it a \EMPH{relevant neighborhood}.
\end{itemize}

Then our goal reduces to the following problem:
For each vertex $s\in P$ and $r\in [\ecc(s_P)-3\Delta,\ecc(s_P)+\Delta]$, compute the interval representation of $\widehat B_r(s)$. 
The interval representations of the sets $\widehat B_r(s)$ in $\lambda_P$ satisfy the same bound,
where $\lambda_P$ is the restriction of $\lambda$ on $R_P$. 
Since the total number of relevant neighborhoods is 
$O(n\Delta)$ for all pieces of $\mathcal L$, the total complexity of the interval representations of all relevant neighborhoods is $\tildeo (n^2\Delta/\rho + n\Delta\rho^3)$.
To achieve our new goal, we first compute $\widehat B_r(p)$ for all boundary vertices $p$ and for all indices $r$ in $O(n^2/\Delta)$ time.
Then we can compute $\widehat B_r(s)$ for all vertices $s$ of each piece $P$ using the inductive formula: 
Let $N[s]$ denote the set of neighbors of $s$ in $G$ including $s$.
\[\widehat B_r(s)=\bigcup_{s'\in N[s]} \widehat B_{r-1}(s').\] To evaluate this recurrence, we use the offline \EMPH{interval searching} problem. Given a set of input disks, each associated with a set of disjoint intervals, and a set of query disks, the goal is to compute, for each query disk, the union of the intervals associated with the
input disks intersecting it. 
We apply this data structure to compute $\widehat B_r(s)$ by increasing $r$ from $\ecc(s_P)-3\Delta$ to $\ecc(s_P)+\Delta$. Initially, we have $\textsf{Rep}_{\lambda_P}(\widehat B_{r}(s))$ for all boundary vertices $s$ and all $r$. For each non-boundary vertex, we initialize it as an empty set.
For a fixed value $r$, we construct the interval searching data structure
on all the disks corresponding to the vertices of $P$. Here, each disk corresponding to a vertex $s'\in P$ is associated with $\textsf{Rep}_{\lambda_P}(\widehat B_{r-1}(s'))$, which is a set of intervals.
Then we can compute $\textsf{Rep}_{\lambda_P}(\widehat B_r(s))$ for each vertex $s\in P$ by querying the disk corresponding to $s$ due to the inductive formula.

\subparagraph*{Offline interval searching.}
Using exponential search, we reduce offline interval searching to the following \EMPH{interval covering} problem: Given a set of input disks, each associated with an interval, and a query disk $Q$ with an interval $I$, determine whether the union of the intervals associated with the input disks intersecting $Q$ covers $I$. 
For any parameter $h\ge 1$, we use the rainbow intersection searching data structures 
from Section~\ref{sec:voronoi} to construct an interval covering data structure 
in $\tildeo(L_I/h+h^2N_I)$ time for disks of arbitrary radii and 
in expected $\tildeo(L_I/h+hN_I)$ time for unit disks,
where $L_I$ and $N_I$ are the total length and number of input intervals, respectively. 
In both cases, a query takes $\tildeo(L/h+h)$ time, where $L$ is the length of the query interval.

We partition the interval domain $U=\{1,\dots,n\}$
into blocks of length $h$. For a block $H$, let $\mathcal D_\text{fully}$ be the set of input disks whose intervals cover $H$, and let $\mathcal D_\text{partial}$ be the set of input disks whose intervals intersect but do not cover $H$. For each block $H$ intersecting the query interval $I$, we proceed as follows:

\begin{itemize}
\item If $I$ fully covers $H$, we first test whether $Q$ intersects a disk in $\mathcal D_\text{fully}$ using the additively weighted Voronoi diagram of their centers, with their radii as weights. 
\item If $I$ fully covers $H$ and no disk in $\mathcal D_\text{fully}$ intersects $Q$, we handle $\mathcal D_\text{partial}$. Assigning each position in $H$ a distinct color and each disk the colors in its interval, we use rainbow intersection searching to test whether $Q$ intersects a disk of every color. We use Lemma~\ref{lem:weighted-multicolored} for disk graphs, and Lemma~\ref{cor:rainbow-intersection} for unit disk graphs.
\item If $I$ partially intersects $H$, we first use the same Voronoi diagram to test whether $Q$ intersects a disk in $\mathcal D_\text{fully}$. If so, $I\cap H$ is covered.
\item If $I$ partially intersects $H$ and no disk in $\mathcal D_\text{fully}$ intersects $Q$, we handle $\mathcal D_\text{partial}$. For each position $i\in I\cap H$, we use an additively weighted Voronoi diagram for the disks in $\mathcal D_\text{partial}$ whose intervals contain $i$ to test whether $i$ is covered.
\end{itemize}

Note that a disk in $\mathcal D_\text{partial}$ may receive multiple colors, since its interval may contain several positions of $H$; this is why we use a multicolored data structure. Analyzing the construction and queries gives the interval covering bounds stated above, and hence the same bounds for offline interval searching. Combined with the reduction above, these bounds yield Theorem~\ref{thm:intro-diameter}. A similar application of the framework and our data structures yields the distance oracle in Theorem~\ref{thm:intro-oracle}; see Appendix~\ref{sec:oracle} for details.

\subparagraph*{Comparison with the previous algorithm for unit disks.}
Our algorithm follows the framework of~\cite{chan2025truly} for square graphs, replacing their rainbow intersection searching data structure with our data structure for disks. 
Compared with their algorithm for unit-disk graphs, our algorithm is faster and its implementation and analysis are simpler. It also applies to disks of arbitrary radii.
We briefly explain why our algorithm is simpler. 
No rainbow intersection searching data structure for unit disks was known to Chan et al.~\cite{chan2025truly}. Instead, their unit-disk algorithm partitions the input disks into 36 types and applies their interval searching data structure 
separately to each type. This requires switching the vertex ordering and the corresponding interval representations across types and rounds.
Furthermore, to obtain a subquadratic-time bound, 
they were required to treat small and large LDD pieces. In contrast, our data structure applies directly to the entire disk set, so we use a single global vertex ordering and avoid both representation switching and the small/large-piece case distinction.
Therefore, ours is significantly simpler than theirs.

\section{Conclusion}
We studied multicolored farthest-color Voronoi diagrams and used them to develop rainbow intersection searching data structures for disks.
Combining them with the framework of~\cite{chan2025truly}, we obtain a truly subquadratic-time algorithm for computing the diameter of a disk graph and an exact distance oracle with truly subquadratic preprocessing time and space.
For unit-disk graphs, our algorithm improves the previous running time and simplifies the previous algorithm.
We conclude with several open problems.

\begin{itemize}
\item For intersection graphs of constant-complexity pseudodisks, an additive-two approximation to the diameter is known in truly subquadratic time~\cite{de2026single}.
Can the exact diameter be computed in truly subquadratic time? 

\item Can the unweighted multicolored FCVD be constructed in $\tildeo(nk)$ time?

\item Does the additively weighted multicolored FCVD have complexity $O(nk)$, and can it be constructed in $\tildeo(nk)$ time?
The proof for the unweighted case relies on the convexity of the cells of nearest-point Voronoi diagrams. This property does not necessarily hold in the additively weighted case.

\item Can the multicolored FCVD and the associated rainbow intersection searching data structures be applied to other problems on geometric intersection graphs?
\end{itemize}

\bibliography{papers}

\begin{thebibliography}{10}

\bibitem{abboud2016approximation}
Amir Abboud, Virginia Vassilevska~Williams, and Joshua Wang.
\newblock Approximation and fixed parameter subquadratic algorithms for radius and diameter in sparse graphs.
\newblock In {\em Proceedings of the 27th Annual ACM-SIAM Symposium on Discrete Algorithms (SODA 2016)}, pages 377--391, 2016.
\newblock \href {https://doi.org/10.1137/1.9781611974331.ch28} {\path{doi:10.1137/1.9781611974331.ch28}}.

\bibitem{abellanas2006farthest}
Manuel Abellanas, Ferran Hurtado, Christian Icking, Rolf Klein, Elmar Langetepe, Lihong Ma, Bel\'{e}n Palop, and Vera Sacrist\'{a}n.
\newblock The farthest color {V}oronoi diagram and related problems.
\newblock Technical Report 002, Rheinische Friedrich--Wilhelms--Universit\"{a}t Bonn, 2006.

\bibitem{an_et_al:LIPIcs.SoCG.2025.7}
Shinwoo An, Eunjin Oh, and Jie Xue.
\newblock Single-source shortest path problem in weighted disk graphs.
\newblock In {\em Proceedings of the 41st International Symposium on Computational Geometry (SoCG 2025)}, volume 332, pages 7:1--7:15, 2025.
\newblock \href {https://doi.org/10.4230/LIPIcs.SoCG.2025.7} {\path{doi:10.4230/LIPIcs.SoCG.2025.7}}.

\bibitem{bae2014tight}
Sang~Won Bae.
\newblock Tight bound and improved algorithm for farthest-color {V}oronoi diagrams of line segments.
\newblock {\em Computational Geometry}, 47(8):779--788, 2014.
\newblock \href {https://doi.org/10.1016/j.comgeo.2014.04.005} {\path{doi:10.1016/j.comgeo.2014.04.005}}.

\bibitem{bae2025higher}
Sang~Won Bae, Nicolau Oliver, and Evanthia Papadopoulou.
\newblock Higher-order color {V}oronoi diagrams and the colorful {Clarkson-Shor} framework.
\newblock In {\em Proceedings of the 41st International Symposium on Computational Geometry (SoCG 2025)}, volume 332, pages 12:1--12:19, 2025.
\newblock \href {https://doi.org/10.4230/LIPIcs.SoCG.2025.12} {\path{doi:10.4230/LIPIcs.SoCG.2025.12}}.

\bibitem{bae2026abstract}
Sang~Won Bae, Nicolau Oliver, and Evanthia Papadopoulou.
\newblock Abstract color {V}oronoi diagrams and circular sequences of color permutations.
\newblock In {\em Proceedings of the 34th Annual European Symposium on Algorithms (ESA 2026)}, volume 388, pages 138:1--138:20, 2026.
\newblock \href {https://doi.org/10.4230/LIPIcs.ESA.2026.138} {\path{doi:10.4230/LIPIcs.ESA.2026.138}}.

\bibitem{brewer2025optimal}
Bruce~W. Brewer and Haitao Wang.
\newblock An optimal algorithm for shortest paths in unweighted disk graphs.
\newblock In {\em Proceedings of the 33rd Annual European Symposium on Algorithms (ESA 2025)}, volume 351, pages 31:1--31:8, 2025.
\newblock \href {https://doi.org/10.4230/LIPIcs.ESA.2025.31} {\path{doi:10.4230/LIPIcs.ESA.2025.31}}.

\bibitem{cabello2018subquadratic}
Sergio Cabello.
\newblock Subquadratic algorithms for the diameter and the sum of pairwise distances in planar graphs.
\newblock {\em ACM Transactions on Algorithms}, 15(2):21:1--21:38, 2018.
\newblock \href {https://doi.org/10.1145/3218821} {\path{doi:10.1145/3218821}}.

\bibitem{chan2025truly}
Timothy~M. Chan, Hsien-Chih Chang, Jie Gao, S\'{a}ndor Kisfaludi-Bak, Hung Le, and Da~Wei Zheng.
\newblock Truly subquadratic time algorithms for diameter and related problems in graphs of bounded {VC}-dimension.
\newblock In {\em Proceedings of the 66th {IEEE} Annual Symposium on Foundations of Computer Science (FOCS 2025)}, pages 2728--2765, 2025.
\newblock \href {https://doi.org/10.1109/FOCS63196.2025.00140} {\path{doi:10.1109/FOCS63196.2025.00140}}.

\bibitem{chan_et_al:LIPIcs.SoCG.2026.29}
Timothy~M. Chan, Hsien-Chih Chang, Jie Gao, S\'{a}ndor Kisfaludi-Bak, Hung Le, and Da~Wei Zheng.
\newblock Charting the diameter computation landscape of intersection graphs in {3D} and above.
\newblock In {\em Proceedings of the 42nd International Symposium on Computational Geometry (SoCG 2026)}, volume 367, pages 29:1--29:15, 2026.
\newblock \href {https://doi.org/10.4230/LIPIcs.SoCG.2026.29} {\path{doi:10.4230/LIPIcs.SoCG.2026.29}}.

\bibitem{chan2026charting}
Timothy~M. Chan, Hsien-Chih Chang, Jie Gao, S{\'a}ndor Kisfaludi-Bak, Hung Le, and Da~Wei Zheng.
\newblock Charting the landscape of diameter computation on geometric intersection graphs in the plane.
\newblock In {\em Proceedings of the 53rd International Colloquium on Automata, Languages, and Programming (ICALP 2026)}, volume 374, pages 54:1--54:22, 2026.
\newblock \href {https://doi.org/10.4230/LIPIcs.ICALP.2026.54} {\path{doi:10.4230/LIPIcs.ICALP.2026.54}}.

\bibitem{chang2024diameterplusone}
Hsien-Chih Chang, Jie Gao, and Hung Le.
\newblock Computing diameter +1 in truly subquadratic time for unit-disk graphs, 2024.
\newblock arXiv:2401.12881v2.
\newblock \href {https://doi.org/10.48550/arXiv.2401.12881} {\path{doi:10.48550/arXiv.2401.12881}}.

\bibitem{chang_et_al:LIPIcs.SoCG.2024.38}
Hsien-Chih Chang, Jie Gao, and Hung Le.
\newblock Computing diameter+2 in truly-subquadratic time for unit-disk graphs.
\newblock In {\em Proceedings of the 40th International Symposium on Computational Geometry (SoCG 2024)}, volume 293, pages 38:1--38:14, 2024.
\newblock \href {https://doi.org/10.4230/LIPIcs.SoCG.2024.38} {\path{doi:10.4230/LIPIcs.SoCG.2024.38}}.

\bibitem{de2025nlog}
Mark de~Berg and Sergio Cabello.
\newblock An {$O(n\log n)$} algorithm for single-source shortest paths in disk graphs.
\newblock In {\em Proceedings of the 33rd Annual European Symposium on Algorithms (ESA 2025)}, volume 351, pages 81:1--81:15, 2025.
\newblock \href {https://doi.org/10.4230/LIPIcs.ESA.2025.81} {\path{doi:10.4230/LIPIcs.ESA.2025.81}}.

\bibitem{de2026single}
Mark de~Berg, Bart M.~P. Jansen, and Jeroen S.~K. Lamme.
\newblock Single-source shortest paths and almost exact diameter in pseudodisk graphs, 2026.
\newblock Accepted at FOCS 2026.
\newblock \href {https://doi.org/10.48550/arXiv.2604.23171} {\path{doi:10.48550/arXiv.2604.23171}}.

\bibitem{ducoffe2022diameter}
Guillaume Ducoffe, Michel Habib, and Laurent Viennot.
\newblock Diameter, eccentricities and distance oracle computations on {$H$}-minor free graphs and graphs of bounded (distance) {V}apnik–{C}hervonenkis dimension.
\newblock {\em SIAM Journal on Computing}, 51(5):1506--1534, 2022.
\newblock \href {https://doi.org/10.1137/20M136551X} {\path{doi:10.1137/20M136551X}}.

\bibitem{duraj_et_al:LIPIcs.ESA.2024.51}
Lech Duraj, Filip Konieczny, and Krzysztof Pot\k{e}pa.
\newblock Better diameter algorithms for bounded {VC}-dimension graphs and geometric intersection graphs.
\newblock In {\em Proceedings of the 32nd Annual European Symposium on Algorithms (ESA 2024)}, volume 308, pages 51:1--51:18, 2024.
\newblock \href {https://doi.org/10.4230/LIPIcs.ESA.2024.51} {\path{doi:10.4230/LIPIcs.ESA.2024.51}}.

\bibitem{eigenwillig2006exact}
Arno Eigenwillig, Lutz Kettner, Elmar Sch{\"o}mer, and Nicola Wolpert.
\newblock Exact, efficient, and complete arrangement computation for cubic curves.
\newblock {\em Computational Geometry}, 35(1--2):36--73, 2006.
\newblock \href {https://doi.org/10.1016/j.comgeo.2005.10.003} {\path{doi:10.1016/j.comgeo.2005.10.003}}.

\bibitem{gawrychowski2021voronoi}
Pawe{\l} Gawrychowski, Haim Kaplan, Shay Mozes, Micha Sharir, and Oren Weimann.
\newblock {V}oronoi diagrams on planar graphs, and computing the diameter in deterministic {$\tilde{O}(n^{5/3})$} time.
\newblock {\em SIAM Journal on Computing}, 50(2):509--554, 2021.
\newblock \href {https://doi.org/10.1137/18M1193402} {\path{doi:10.1137/18M1193402}}.

\bibitem{HEMMER2016110}
Michael Hemmer, Michal Kleinbort, and Dan Halperin.
\newblock Optimal randomized incremental construction for guaranteed logarithmic planar point location.
\newblock {\em Computational Geometry}, 58:110--123, 2016.
\newblock \href {https://doi.org/10.1016/j.comgeo.2016.07.006} {\path{doi:10.1016/j.comgeo.2016.07.006}}.

\bibitem{hershberger1989upper}
John Hershberger.
\newblock Finding the upper envelope of {$n$} line segments in {$O(n\log n)$} time.
\newblock {\em Information Processing Letters}, 33(4):169--174, 1989.
\newblock \href {https://doi.org/10.1016/0020-0190(89)90136-1} {\path{doi:10.1016/0020-0190(89)90136-1}}.

\bibitem{huttenlocher1991upper}
Daniel~P. Huttenlocher, Klara Kedem, and Micha Sharir.
\newblock The upper envelope of {V}oronoi surfaces and its applications.
\newblock In {\em Proceedings of the 7th Annual Symposium on Computational Geometry (SoCG 1991)}, pages 194--203, 1991.
\newblock \href {https://doi.org/10.1145/109648.109670} {\path{doi:10.1145/109648.109670}}.

\bibitem{huttenlocher1993upper}
Daniel~P. Huttenlocher, Klara Kedem, and Micha Sharir.
\newblock The upper envelope of {V}oronoi surfaces and its applications.
\newblock {\em Discrete \& Computational Geometry}, 9(3):267--291, 1993.
\newblock \href {https://doi.org/10.1007/BF02189323} {\path{doi:10.1007/BF02189323}}.

\bibitem{kaplan2020dynamic}
Haim Kaplan, Wolfgang Mulzer, Liam Roditty, Paul Seiferth, and Micha Sharir.
\newblock Dynamic planar {V}oronoi diagrams for general distance functions and their algorithmic applications.
\newblock {\em Discrete \& Computational Geometry}, 64(3):838--904, 2020.
\newblock \href {https://doi.org/10.1007/s00454-020-00243-7} {\path{doi:10.1007/s00454-020-00243-7}}.

\bibitem{10.1145/941079.941089}
Fabian Kuhn, Roger Wattenhofer, and Aaron Zollinger.
\newblock Ad-hoc networks beyond unit disk graphs.
\newblock In {\em Proceedings of the 2003 Joint Workshop on Foundations of Mobile Computing}, pages 69--78, 2003.
\newblock \href {https://doi.org/10.1145/941079.941089} {\path{doi:10.1145/941079.941089}}.

\bibitem{doi:10.1137/20M1388371}
Chih-Hung Liu.
\newblock Nearly optimal planar {$k$} nearest neighbors queries under general distance functions.
\newblock {\em SIAM Journal on Computing}, 51(3):723--765, 2022.
\newblock \href {https://doi.org/10.1137/20M1388371} {\path{doi:10.1137/20M1388371}}.

\bibitem{mantas2025farthest}
Ioannis Mantas, Evanthia Papadopoulou, Rodrigo~I. Silveira, and Zeyu Wang.
\newblock The farthest color {V}oronoi diagram in the plane.
\newblock {\em Algorithmica}, 87(10):1393--1419, 2025.
\newblock \href {https://doi.org/10.1007/s00453-025-01311-1} {\path{doi:10.1007/s00453-025-01311-1}}.

\bibitem{roditty2013fast}
Liam Roditty and Virginia Vassilevska~Williams.
\newblock Fast approximation algorithms for the diameter and radius of sparse graphs.
\newblock In {\em Proceedings of the 45th Annual ACM Symposium on Theory of Computing (STOC 2013)}, pages 515--524, 2013.
\newblock \href {https://doi.org/10.1145/2488608.2488673} {\path{doi:10.1145/2488608.2488673}}.

\end{thebibliography}
\section*{AI Disclosure}
The connection between rainbow intersection searching and farthest-color Voronoi diagrams is an observation of the authors. The result on unweighted multicolored farthest-color Voronoi diagrams in Section~\ref{sec:rainbow-unit} was developed through discussions with ChatGPT-5.6 Sol. ChatGPT-6 Astra was also used to assist in writing this paper. The authors take full responsibility for the content and correctness of the paper.

\newpage
\appendix

\section{Algorithmic ingredients for diameter and distance oracles}\label{sec:framework}\label{sec:preliminaries}
In this section, we present the algorithmic ingredients used to compute the diameter and construct distance oracles for disk graphs.
Our approach is based on the framework of~\cite{chan2025truly} for \emph{square} graphs.
This framework applies to geometric intersection graphs satisfying the following conditions:
(i) the generalized distance VC-dimension is bounded,
(ii) BFS can be implemented in near-linear time, and
(iii) there exists an efficient data structure for the rainbow colored intersection searching problem.
We will see in Appendix~\ref{sec:graph-tools} that disk graphs satisfy Conditions (i) and (ii).
For square graphs, 
the authors of~\cite{chan2025truly} showed that Condition (iii) also holds.
However, for unit-disk graphs, they resorted to a different approach involving additional technical modifications instead of showing that Condition (iii) holds.
Section~\ref{sec:voronoi} gives the structures for rainbow intersection searching on disks, including the improved unit-disk bound in Lemma~\ref{cor:rainbow-intersection}.

\subsection{Algorithmic ingredients}\label{sec:graph-tools}
In this subsection, we recall the graph tools used by both applications.

\subparagraph*{Breadth-first search in disk graphs.}
Although a disk graph may have $\Theta(n^2)$ edges in the worst
case, a BFS tree can be computed implicitly in $\tildeo(n)$ time
using the dynamic nearest-neighbor data structure of~\cite{kaplan2020dynamic,doi:10.1137/20M1388371}. 
For a dynamic set $\mathcal Q$ of points where each point $q\in \mathcal Q$ has a distance function $\delta_q(\cdot)$, this data structure supports
insertions, deletions, and queries that, for a point $x\in\mathbb R^2$,
return a point $q\in\mathcal Q$ minimizing $\delta_q(x)$, all in
$\tildeo(1)$ time.  
We use the data structure for the distance
functions $\delta_B(x)=\|x-c_B\|-r_B$, where $c_B$ and $r_B$ denote
the center and radius of a disk $B$, respectively. We store the disk centers in $\mathcal Q$.

We now implement BFS as follows. Initially, $\mathcal Q$ contains all
disks except the source disk. 
We begin by processing the source disk. 
When a disk $B=(c_B,r_B)$ is processed, we
repeatedly query the data structure with $c_B$. Let $B'$ be the returned
disk. If $\delta_{B'}(c_B) \le r_B$, 
then $B$ and $B'$ intersect, so the vertex corresponding to $B'$ is
discovered, deleted from $\mathcal Q$, and added to the BFS queue.
Otherwise, no undiscovered disk intersects $B$, and we stop processing
$B$. 
We then process the first disk in the BFS queue. We repeat this until the BFS queue becomes empty. 
Since each successful query deletes one disk and each processed disk
causes at most one unsuccessful query, the total number of 
operations is $O(n)$. Thus, using the geometric representation of the
graph, BFS can be simulated in  $\tildeo(n)$ time.

\subparagraph*{Distance VC-dimension.}
Several previous works on the diameter problem for geometric intersection
graphs and minor-free graphs~\cite{chan2025truly,
chang_et_al:LIPIcs.SoCG.2024.38,ducoffe2022diameter}
use VC-dimensions of neighborhood-ball set systems.
Let $(X,\mathcal R)$ be a set system, where $X$ is a ground set and
$\mathcal R$ is a family of subsets of $X$. A subset $A\subseteq X$ is
said to be \EMPH{shattered} by $\mathcal R$ if, for every subset
$Y\subseteq A$, there exists a range $R\in\mathcal R$ such that  %
$A\cap R=Y$. Equivalently, $\{A\cap R : R\in\mathcal R\}=2^A$.
The \EMPH{VC-dimension} of $(X,\mathcal R)$ is the maximum cardinality
of a subset of $X$ shattered by $\mathcal R$.
The \EMPH{dual set system} of $(X,\mathcal R)$ is the set system
$(\mathcal R^*,X^*)$ defined as follows. The ground set
$\mathcal R^*=\{q_R:R\in\mathcal R\}$ consists of elements indexed
by the ranges of $\mathcal R$. Each element $x\in X$ induces a dual range
$x^*\in X^*$ given by
$x^*=\{q_R\in\mathcal R^*:x\in R\}$.
The VC-dimension of $(\mathcal R^*,X^*)$ is called the
\EMPH{dual VC-dimension} of $(X,\mathcal R)$.

Now we define the generalized distance VC-dimension of an unweighted graph $G=(V,E)$.
For a vertex $v\in V$, and an integer
$k\ge 0$, let
$B_k[v]=\{u\in V:\operatorname{dist}_G(u,v)\le k\}$.
Let
$\mathcal B(G)=\{B_k[v]:v\in V,\ k\in\mathbb Z_{\ge 0}\}$.
The VC-dimension of the set system $(V,\mathcal B(G))$ is called the
\EMPH{distance VC-dimension} of $G$.
Let 
$\widetilde B_k[v]=\{(u,r)\in V\times\mathbb Z:
\operatorname{dist}_G(u,v)\le r+k\}$
for a vertex $v\in V$ and an integer $k$, and let
$\widetilde{\mathcal B}(G)=
\{\widetilde B_k[v]:v\in V,\ k\in\mathbb Z\}$.
The VC-dimension of the set system
$(V\times\mathbb Z,\widetilde{\mathcal B}(G))$ is called the
\EMPH{generalized distance VC-dimension} of $G$. 
The generalized ball system is self-dual up to relabeling: for all
$u,v\in V$ and $r,k\in\mathbb Z$,
$(u,r)\in \widetilde B_k[v]$ if and only if
$(v,k)\in \widetilde B_r[u]$. 
Thus, if the generalized distance VC-dimension of $G$ is at most $d$,
then the dual VC-dimension of
$(V\times\mathbb Z,\widetilde{\mathcal B}(G))$ is also at most $d$. 
Disks form a family of pseudo-disks. The generalized distance VC-dimension
of a pseudo-disk intersection graph is at most $4$~\cite{
chan2025truly,chang_et_al:LIPIcs.SoCG.2024.38}, which gives the following.

\begin{lemma}\label{lem:disk-graph-generalized-vc}
The distance VC-dimension and the generalized distance VC-dimension
of a disk graph are both at most $4$.
\end{lemma}

As in~\cite{chan2025truly}, 
we use offset balls rather than only ordinary
neighborhood balls. Let $\omega:V\to\mathbb Z$ be an offset function.
For $v\in V$ and $k\in\mathbb Z$, define the \EMPH{offset ball}
$B^{\omega}_k[v]=
\{u\in V:\operatorname{dist}_G(u,v)\le k+\omega(u)\}$.
For subsets $C\subseteq V$ and $I\subseteq\mathbb Z$, define the
corresponding offset-ball set system
$\mathcal B^\omega(C,I)=
\{B^{\omega}_k[v]:v\in C,\ k\in I\}$.
The ordinary ball system is the special case $\omega= 0$.

\begin{lemma}\label{lem:offset-ball-dual-vc}
Let $G$ have generalized distance VC-dimension at most $d$. Then, for
every offset function $\omega:V\to\mathbb Z$, every $C\subseteq V$, and
every $I\subseteq\mathbb Z$, the offset-ball set system
$(V,\mathcal B^\omega(C,I))$ has dual VC-dimension at most $d$.
\end{lemma}

\begin{proof}
Identify the ground set of the dual system with the index set $C\times I$,
where $(v,k)$ represents the range $B^{\omega}_k[v]$.
For a vertex $u\in V$, the dual range induced by $u$ is
$u^*=\{(v,k)\in C\times I:u\in B^{\omega}_k[v]\}$.
By the definition of offset balls,
$u^*=\{(v,k)\in C\times I:
\operatorname{dist}_G(u,v)\le k+\omega(u)\}$.
This is exactly the restriction of the generalized ball
$\widetilde B_{\omega(u)}[u]$ to the ground set
$C\times I\subseteq V\times\mathbb Z$.
Hence the dual of $(V,\mathcal B^\omega(C,I))$ is a restriction of a
subsystem of the generalized distance ball system. Restrictions and
subsystems cannot increase VC-dimension, so the dual VC-dimension is at
most the generalized distance VC-dimension of $G$, which is at most $d$.
\end{proof}

\subparagraph*{Stabbing paths.}
A key property of set systems of bounded dual VC dimension is the
existence of a stabbing path.
Let $(X,\mathcal R)$ be a finite set system with $n=|X|$ and
$m=|\mathcal R|$, and let $\lambda$ be an ordering of $X$.
Each range $R\in\mathcal R$ can be represented as a collection of
disjoint intervals in $\lambda$, where an interval is a maximal
contiguous subsequence of $\lambda$. Let
$\mathsf{Rep}_\lambda(R)$ denote the set of these intervals. 
For a parameter $\rho>0$, an ordering $\lambda$ is called a
\EMPH{$\rho$-stabbing path} if
$\sum_{R\in\mathcal R} |\mathsf{Rep}_\lambda(R)|
=
\tildeo(mn/\rho + m\rho^{d-1})$,
where $d$ is the dual VC dimension of
$(X,\mathcal R)$.\footnote{The authors of~\cite{chan2025truly} use $d$ to denote the \EMPH{dual shatter dimension} of $(X,\mathcal R)$ in the definition of a $\rho$-stabbing path. By the Sauer--Shelah
lemma, the dual shatter dimension is at most its dual VC-dimension.} A $\rho$-stabbing path can be
computed in $\tildeo(T_0(n)\cdot \rho)$ time with high probability,
given an \EMPH{element reporting oracle} that enumerates all elements of
a query range in $T_0(n)$ time~\cite{chan2025truly}.

In our setting, the ranges are offset balls $B^{\omega}_k[u]$.
Given $(u,k)$, we can enumerate all elements of $B^{\omega}_k[u]$ in
$\tildeo(n)$ time by computing all graph distances from $u$ via an
implicit BFS in the disk graph and then filtering the vertices $x$
satisfying
$\operatorname{dist}_G(u,x)\le k+\omega(x)$.
By Lemma~\ref{lem:offset-ball-dual-vc}, these offset-ball systems have
dual VC dimension at most $4$ in disk graphs.

\begin{lemma}[\cite{chan2025truly}]\label{lem:disk-offset-stabbing}
Let $G=(V,E)$ be a disk graph.
Let $\omega:V\to\mathbb Z$ be any offset function, and let
$\mathcal R$ be any finite family of offset balls $B^{\omega}_k[u]$.
Then a $\rho$-stabbing path for $(V,\mathcal R)$ can be computed in
$\tildeo(n\rho)$ time with high probability. Moreover,
$\sum_{R\in\mathcal R} |\mathsf{Rep}_\lambda(R)|
=
\tildeo(|\mathcal R|\,n/\rho+|\mathcal R|\,\rho^3)$.
\end{lemma}

\subparagraph*{Low-diameter decomposition.}
We compute a low-diameter decomposition $\mathcal L$ of $G$ with strong diameter $\Delta$, where $\Delta$ is a parameter which will be specified later. A \EMPH{low-diameter decomposition} (LDD) of $G$ is a decomposition of the vertex set of $G$ into \EMPH{pieces} such that 
    the subgraph of $G$ induced by each piece is connected and has strong diameter $O(\Delta)$, and the total number of boundary vertices is $\tildeo(n/\Delta)$. Here, a \EMPH{boundary vertex} $v$ is a vertex that is adjacent to a vertex contained in a piece not containing $v$.
    For a piece $P$, we use $\partial P$ to denote the set of boundary vertices of $P$.

It is well-known that every graph admits a low-diameter decomposition. Moreover, it can be computed by applying BFS as follows~\cite{chan2025truly}. We compute pieces one by one, and let $U$ be the set of vertices of $V$ not contained in the pieces that have been generated so far. Then we pick an arbitrary vertex $v \in U$ and run a BFS algorithm on the subgraph $G[U]$ of $G$ induced by $U$ starting from $v$.
This yields the BFS layers $L_i$ where $L_i$ consists of the vertices of $U$ of distance exactly $i$ from $v$ in $G[U]$. Then BFS terminates when either $L_i=\emptyset$ or $|L_i|+|L_{i-1}|\leq (8\ln n)|L_{\leq i}|/\Delta$, where $L_{\leq i}$ is the union of $L_0,L_1,L_2,\ldots,L_i$. 
After this terminates, we remove all vertices in $L_{\leq i-1}$ from $U$, and the removed vertices form a new piece of the LDD.
Then we restart the process with the remaining vertices of $U$. 
The total running time is $\tildeo (n)$ if $G$ is a disk graph due to the implicit BFS.

\begin{restatable}{lemma}{ldd}\label{lem:ldd}
   Given a set $\mathcal D$ of disks and a diameter parameter $\Delta$, we can compute a low-diameter decomposition of the intersection graph of $\mathcal D$ in $\tildeo(n)$ time.
\end{restatable}

\subsection{Interval searching}\label{sec:DS}
In this subsection, we construct an offline interval searching data structure using the rainbow intersection searching structures from Section~\ref{sec:voronoi}.

\begin{problembox}[title={Problem: Offline interval searching problem}]
\begin{problemio}
  \item[Input:] A set $\mathcal D$ of disks in the plane, where each disk $D$ is associated with a set $\mathcal J_D$ of disjoint intervals, and a set $\mathcal Q$ of query disks.

  \item[Goal:] For each query disk $Q\in\mathcal Q$,
compute the union of all intervals in $\mathcal J_D$ over disks $D\in\mathcal D$ intersecting $Q$.

\end{problemio}
\end{problembox}

We now construct the interval searching data structure used in
Appendices~\ref{sec:algo} and~\ref{sec:oracle}, using the rainbow intersection searching structures from Section~\ref{sec:voronoi} as our geometric primitives.
We first solve interval covering in Appendix~\ref{sec:interval_covering}
and then obtain the offline interval searching bound of
Lemma~\ref{lem:intervalsearching} in
Appendix~\ref{sec:interval_searching}.
Both reductions follow~\cite{chan2025truly}.
We give their implementation and analysis with our preprocessing
bounds, since these determine the running times of both graph
applications.

\subsubsection{Interval covering}\label{sec:interval_covering}
In the offline interval searching problem, each object of $\mathcal D$ might have several disjoint intervals. To make the description easier, 
we duplicate each object $D$ to $t$ copies, where $t$ is the number of disjoint intervals of $J_D$. Each copy is now associated with a single interval of $\mathcal J_D$. 
In this way, the total number (and the total length) of input and output intervals does not change.
We use the following \EMPH{covering} problem as an intermediate step.

\IntervalCoveringProblem

We obtain the following construction and query bounds.
Here,
let $N_{I}$ be the total number of input intervals, and let $L_{I}$ be the total length of the input intervals.

\begin{lemma}
\label{lem:intervalcovering}
For any parameter $h \ge 1$, we can construct a data structure for the interval covering problem 
in $\tildeo(L_I/h + h^2 N_I)$ time supporting $\tildeo(L/h + h)$ query time,
where $L$ denotes the length of the query interval. 
In the case of unit disks, the expected construction time improves to $\tildeo(L_I/h + h N_I)$.
\end{lemma}

Let $U$ be the smallest interval containing all input intervals. 
We partition $U$ into contiguous blocks, each of length $h$. An interval (which is either associated with a disk of $\mathcal D$ or a query interval) fully covers some sequence of ``internal'' blocks and partially covers at most two ``boundary'' blocks.
We store and process only blocks that intersect at least one input interval.

More specifically, for each block $H$, 
we process objects of $\mathcal D$ whose intervals intersect $H$. 
As mentioned earlier, there are two types of objects of $\mathcal D$: 
let $\mathcal D_\text{fully}$ be the set of objects of $\mathcal D$ that fully cover $H$, and let $\mathcal D_\text{partial}$ be the set of objects of $\mathcal D$ that partially intersect $H$. 

\subparagraph*{Description of the data structure.}
The data structure for $\mathcal D_\text{fully}$ is simply a (plain) additively weighted Voronoi diagram constructed as follows. 
Let $Q$ be a query disk and $I$ be a query interval intersecting $H$. The purpose of the data structure constructed here is to check if the union of the intervals of the disks of $\mathcal D_\text{fully}$ intersecting $Q$ covers $I\cap H$. For this, observe that, 
if there is at least one object $D$ of $\mathcal D_\text{fully}$ with $D\cap Q\neq \emptyset$, then we can immediately ensure that $H\cap I$ is covered by intervals of the objects intersecting $Q$. To address this case, we construct the (plain) additively weighted Voronoi diagram of the centers of the disks of $\mathcal D_\text{fully}$ using the radii as the weights.

Now we describe the data structure for 
$\mathcal D_\text{partial}$.
We construct two types of data structures, one for query intervals fully covering $H$ and one for query intervals partially intersecting $H$. 
First, we build the rainbow colored intersection searching data structure. By treating each integer in the block $H$ as a distinct color, an object $D \in \mathcal D_\text{partial}$ is associated with a set of colors corresponding to $I_D \cap H$. For disks of arbitrary radii, the construction uses the weighted structure of Lemma~\ref{lem:weighted-multicolored}. For unit disks, we use Lemma~\ref{cor:rainbow-intersection}. Second, for each specific color $i \in H$, we independently construct an additively weighted Voronoi diagram comprising only the objects in $\mathcal D_\text{partial}$ whose intervals contain $i$. This auxiliary structure allows us to efficiently verify whether a query object $Q$ intersects any object of $\mathcal D_\text{partial}$ associated with color $i$.

\subparagraph*{Construction time analysis.}
For an object $D \in \mathcal D$, it belongs to $\mathcal D_\text{fully}$ for at most $|I_D|/h$ blocks,
where $|I_D|$ denotes the length of the interval $I_D$ associated with $D$. And $D$
belongs to $\mathcal D_\text{partial}$ for at most two blocks. For the blocks where $D \in \mathcal D_\text{fully}$, the object $D$ contributes $\tildeo(1)$ to the construction time of the additively weighted Voronoi diagram. Thus $D$ contributes $\tildeo(|I_D|/h)$ to the total construction time for these blocks. Recall that $\sum_{D\in\mathcal D} |I_D|=L_I$.
For the blocks where $D\in\mathcal D_\text{partial}$,
each object is associated with at most $h$ colors.
For disks of arbitrary radii, the number of site--color incidences in
one block is at most $h|\mathcal D_\text{partial}|$, so
Lemma~\ref{lem:weighted-multicolored} gives its rainbow structure
in $\tildeo(h^2|\mathcal D_\text{partial}|)$ time.
For unit disks, Lemma~\ref{cor:rainbow-intersection} applies
directly to the physical sites and takes
$\tildeo(h|\mathcal D_\text{partial}|)$ time.
Since each input interval partially intersects at most two blocks,
the total time over all blocks is $\tildeo(h^2N_I)$ for disks of
arbitrary radii and $\tildeo(hN_I)$ for unit disks.
The auxiliary per-color nearest-site structures take
$\tildeo(hN_I)$ time in total, since an object contributes to at
most $h$ colors in each of its at most two boundary blocks.
Thus the total construction time is
$\tildeo(L_I/h+h^2N_I)$ for disks of arbitrary radii and
$\tildeo(L_I/h+hN_I)$ for unit disks.

\subparagraph*{Query algorithm and its analysis.}
For a given query object $Q$ and a query interval $I$ of length $L$, we consider the blocks intersecting $I$ one by one.
The number of blocks fully covered by $I$ is bounded by $L/h$. For each fully covered block, we first check if there is an object of $\mathcal D_\text{fully}$ intersecting $Q$ in $\tildeo(1)$ time. If no such object exists, we query the rainbow colored intersection searching data structure for $\mathcal D_\text{partial}$ in $\tildeo(1)$ time. Thus, the total query time for all fully covered blocks is $\tildeo(L/h)$.

For each block $H$ partially intersected by $I$ (at most two such blocks), we first check if an object of $\mathcal D_\text{fully}$ intersects $Q$ in $\tildeo(1)$ time. If no such object exists, we check for each integer $i \in H\cap I$ if an object of $\mathcal D_\text{partial}$ with color $i$ intersects $Q$ in $\tildeo(1)$ time. Since the number of colors $i$ in $H\cap I$ is at most $h$, the total query time for the partially covered blocks is $\tildeo(h)$.
Therefore, the total query time for a single interval of length $L$ is $\tildeo(L/h + h)$.

\subsubsection{Offline interval searching}\label{sec:interval_searching}

We now combine the covering structure of Appendix~\ref{sec:interval_covering} with interval avoidance to solve the offline interval searching problem introduced in Appendix~\ref{sec:DS}.
Recall that 
we duplicated each object $D$ to $t$ copies, and thus every disk in $\mathcal D$ is associated with a single interval. 
In the following, let $U=\{1,2,\ldots,n\}$ be the domain of the intervals.
This yields the following bound.
\begin{restatable}{lemma}{IntervalSearching}
\label{lem:intervalsearching}
For any parameter $h \ge 1$, the offline interval searching problem
for disks of arbitrary radii can be solved in $\tildeo(L_I/h + h^2 N_I)$ time,
and for unit disks in expected $\tildeo(L_I/h + h N_I)$ time.
Here $N_I$ is the total number of input and output intervals, and $L_I$ is their total length.
\end{restatable}

\subparagraph*{Data structure and its analysis.}
We construct two data structures on $\mathcal D$, one for the interval covering (IC) problem and one for the \EMPH{interval avoidance (IA) problem}. 
The data structure for the interval covering problem is given in Appendix~\ref{sec:interval_covering}. 
In the interval avoidance problem, we process $\mathcal D$ so that, 
given a query disk $Q$ and an interval $I$,
we can check if 
$I_D\cap I= \emptyset$ 
for every disk $D\in\mathcal D$ intersecting $Q$. 
Lemma C.2 of~\cite{chan2025truly} shows that the IA structure can be constructed in $\tildeo(|\mathcal D|)$ time and supports $\tildeo(1)$ query time.%
\footnote{While the authors of~\cite{chan2025truly} provide the reduction from this problem to the rainbow colored intersection searching problem, a careful inspection of their proof shows that the rainbow-colored intersection searching structure can be replaced by a plain additively weighted Voronoi diagram. Therefore, we can use their reduction without any modification.}
Now we analyze the construction time. 
For disks of arbitrary radii, constructing the IC structure takes $\tildeo(L_I/h + h^2 N_I)$ time, and constructing the IA structure  is subsumed within this bound. 
For unit disks, the IC construction time reduces to $\tildeo(L_I/h + h N_I)$, and constructing the IA structure is subsumed within this bound.

\subparagraph*{Query algorithm and its analysis.}
Let $Q$ be a query disk. 
The goal here is to compute 
the union $I_Q$ of all intervals of $\mathcal J_D$ for all disks in $\mathcal D$ intersecting $Q$. 

For this, we 
use exponential search on $U$.  
We call a maximal interval of $U$ not containing any point of $I_Q$ an \EMPH{empty gap}.
The exponential search traverses $U$ by alternating between intervals of $I_Q$ and the empty gaps. 
The exponential search starts with the leftmost point $p$ of $U$. We can check if $p$ is contained in $I_Q$ or not using the avoidance data structure in $\tildeo(1)$ time.
If so, we find the right endpoint of the maximal interval of $I_Q$ having $p$ as its left endpoint.
If not, we find the right endpoint of the empty gap having $p$ as its left endpoint.
The two cases can be handled in the same way, except that we use the IC data structure for the former case, and we use the IA data structure for the latter case.

We show how to do this for the former case first.
We can find the maximal interval $I$ of $I_Q$ having $p$ as its left endpoint as follows.
First, we find the longest interval $I'$ contained in $I_Q$ of length $2^t$ for some integer $t$. 
We do this using the IC data structure with $O(\log n)$ different query intervals. Here, the total length of the query intervals is linear in the length of $I$, up to log factors.
Then let $I''$ be the interval with the same length as $I'$ coming immediately after $I'$. 
Clearly, the right endpoint of $I$ lies in $I''$.
Then to compute the right endpoint of $I$,
we use a binary search on $I''$.
Then we can find the right endpoint of $I$.
Here, we use $O(\log n)$ different query intervals,
and the total length of the query intervals
is linear in the length of $I$, up to log factors.
Therefore, the query time is $\tildeo(|I|/h+h)$ by Lemma~\ref{lem:intervalcovering}, where $|I|$ denotes the length of $I$.

If $p$ is contained in an empty gap, we can find the other endpoint of the empty gap using the IA data structure instead of the IC data structure. Since the query time of the IA data structure is $\tildeo(1)$,
the empty gap can be found in $\tildeo(1)$ time.
After finding the empty gap (or the maximal interval of $I_Q$), we start with the right endpoint of the empty gap (or the maximal interval of $I_Q$). In this way, the total query time is $\tildeo(L_I/h+hN_I)$ as 
the intervals of $I_Q$ found in each step are disjoint, and the query time of the IA structure does not depend on the length of a query interval.
The total time complexity is the sum of the construction costs and operational query costs of both components.

\section{Diameter and eccentricities}\label{sec:diam_DG}
In this section, we present the first $\tildeo(n^{2-1/16})$-time algorithm for computing the diameter of arbitrary disk graphs. For unit-disk graphs, the running time improves to $\tildeo(n^{2-1/12})$.
This resolves an open problem raised in~\cite{chan2025truly}.
Moreover, our algorithm is conceptually simpler than the previous subquadratic-time algorithm of~\cite{chan2025truly}, which applies only to unit-disk graphs.

For a graph $G=(V,E)$, the \EMPH{eccentricity} $\ecc(v)$ of a vertex $v\in V$ is the maximum distance from $v$ to any vertex of $G$, and the diameter of $G$ is $\max_{v\in V}\ecc(v)$.

We compare our algorithm with that of~\cite{chan2025truly} at the end of Section~\ref{sec:applications}.
Appendix~\ref{sec:algo} describes the graph algorithm and reduces
its eccentricity computations to offline interval searching.
In that problem, each object is associated with a set of intervals,
and the goal is to compute the union of intervals corresponding to
objects intersecting a query object.
The required data structure is given in Appendix~\ref{sec:DS}.
Finally, Appendix~\ref{sec:overall_complexity} presents the detailed implementation and the overall running-time analysis.

\subsection{Overall algorithm}\label{sec:algo}
In this subsection, we provide the overall structure of the algorithm of~\cite{chan2025truly} for computing the exact diameter of a geometric intersection graph. 
In the following, let $G=(V,E)$ be the intersection graph of a set $\mathcal D$ of disks in the plane.
Here, we are given $\mathcal D$ as input.
We may assume that $G$ is connected, since a single BFS detects whether its diameter is infinite.

\subparagraph*{Step 1: low-diameter decomposition.}
Using Lemma~\ref{lem:ldd}, we compute a low-diameter decomposition $\mathcal L$ of $G$ with strong diameter $\Delta$, where $\Delta$ is a parameter which will be specified later.

\subparagraph*{Step 2: computing the eccentricity of each vertex.}
Let $P$ be a piece of the LDD $\mathcal L$. 
By adjusting $\Delta$ by a constant factor and rounding it up,
we may assume that the strong diameter of each piece is at most $\Delta$.
For each vertex $s\in P$, our goal is to compute $\ecc(s)$.

For this, we want to compute $B_r(s)$ for all vertices $s\in P$, where $B_r(s):=\{v\in V \mid d(s,v)\leq r\}$, by increasing $r$ from $1$ to $n$.
Then $\ecc(s)$ is the smallest value of $r$ with $B_r(s)= V$. 
However, computing $B_r(s)$ for every vertex $s$ and every radius $r\in\{1,\ldots,n\}$ requires handling $\Theta(n^2)$ neighborhood balls in total.

To resolve this, the algorithm in~\cite{chan2025truly} uses the following two key ideas.

\begin{itemize}
    \item First, one can use a $\rho$-stabbing path to represent each neighborhood $B_r(s)$.
    In particular, let $\lambda$ be a $\rho$-stabbing path for the ranges $\mathcal R = \{ B_r(s) \mid s \in V, r \ge 0 \}$.
    Then the total complexity of the representations is $\sum_{R\in\mathcal R} |\textsf{Rep}_\lambda(R)|=\tildeo (mn/\rho+m\rho^{3})$, where $m=|\mathcal R|$, since the ball system has dual VC-dimension at most 4 by Lemma~\ref{lem:offset-ball-dual-vc}. 
    However, in this case, $m$ can be quadratic, which makes the bound too large. This motivates the second idea.
    
    \item Second, it suffices to compute $\widehat B_r(s)$ for $O(\Delta)$ different values $r$ instead of computing $B_r(s)$ for all possible values $r$. 
    For each piece $P$, we choose an arbitrary boundary vertex $s_P\in\partial P$. Let $R_P$ be the set of points $v\in V(G)$ with $d(v,s_P)\geq \ecc(s_P)-2\Delta$.
    
    Then the farthest point of every vertex of $P$ is contained in $R_P$.
    Moreover, for any point $v$ in $R_P$ and any point $s$ in $P$, we have $d_G(s,v)\in [\ecc(s_P)-3\Delta,\ecc(s_P)+\Delta]$. 
    This holds by the triangle inequality, and its proof can be found in~\cite{chan2025truly}.
    Then we let $\widehat B_r(s) = B_r(s)\cap R_P$, and we call it a \EMPH{relevant neighborhood}.

\end{itemize}

Then our goal reduces to the following problem:
For each vertex $s\in P$ and $r\in [\ecc(s_P)-3\Delta,\ecc(s_P)+\Delta]$, compute the interval representation of $\widehat B_r(s)$.
We use Lemma~\ref{lem:disk-offset-stabbing} to construct a single $\rho$-stabbing path $\lambda$ for the ordinary balls $B_r(s)$ indexed by the pairs $(s,r)$ above.
For each piece $P$, let $\lambda_P$ be the restriction of $\lambda$ to $R_P$.
By Observation~4.2 of~\cite{chan2025truly}, $\widehat B_r(s)$ has at most as many intervals in $\lambda_P$ as $B_r(s)$ has in $\lambda$.
Since the total number of relevant neighborhoods is 
$O(n\Delta)$ for all pieces of $\mathcal L$, the total complexity of the interval representations of all relevant neighborhoods is $\tildeo (n^2\Delta/\rho + n\Delta\rho^3)$.
To achieve our new goal, we first compute $\widehat B_r(p)$ for all boundary vertices $p$ and for all indices $r$ in $O(n^2/\Delta)$ time.
Then we can compute $\widehat B_r(s)$ for all vertices $s$ of each piece $P$ using the inductive formula: 
\[\widehat B_r(s)=\bigcup_{s'\in N[s]} \widehat B_{r-1}(s'),\]
where $N[s]$ is the set of neighbors of $s$ in $G$.

To evaluate this recurrence, we use the offline interval searching problem of Appendix~\ref{sec:DS}.

We apply this data structure to compute $\widehat B_r(s)$ by increasing $r$ from $\max\{1,\ecc(s_P)-3\Delta\}$ to $\ecc(s_P)+\Delta$. Initially, we have $\textsf{Rep}_{\lambda_P}(\widehat B_{r}(s))$ for all boundary vertices $s$ and all $r$.
For each non-boundary vertex $s$, we initialize $\widehat B_r(s)$ to the empty set for $r<\ecc(s_P)-3\Delta$.
For a fixed value $r$, we construct the interval searching data structure
on all the disks corresponding to the vertices of $P$. Here, each disk corresponding to a vertex $s'\in P$ is associated with $\textsf{Rep}_{\lambda_P}(\widehat B_{r-1}(s'))$, which is a set of intervals.
Then we can compute $\textsf{Rep}_{\lambda_P}(\widehat B_r(s))$ for each vertex $s\in P$ by querying the disk corresponding to $s$ due to the inductive formula. Here, it is sufficient to support offline queries.

Using the data structure for the offline interval searching problem for disks from Appendix~\ref{sec:DS}, we provide a detailed implementation and analyze the overall running time in Appendix~\ref{sec:overall_complexity}.

\subsection{Detailed implementation and overall time complexity}
\label{sec:overall_complexity}
In this subsection, we describe the detailed implementation of the algorithm and analyze its running time. 
To make our algorithm more efficient, we adapt the disjoint-shell approach of~\cite{chan2025truly}.
More specifically, if we queried the geometric data structure using cumulative neighborhood balls $\hat{B}_{r-1}(s)$ as we explained in Appendix~\ref{sec:algo}, the input intervals would overlap across $O(\Delta)$ rounds, and 
the total length $L_I$ of the input and output intervals over all $O(\Delta)$ rounds can be as large as $\Theta(n^2\Delta)$.

Instead, we maintain mutually disjoint \EMPH{ball shells}, defined as $\partial \hat{B}_r(s) := \hat{B}_r(s) \setminus \hat{B}_{r-1}(s)$. We process the interval representations of these shells through the geometric data structure. 
Specifically, for each non-boundary vertex $s$, let
$U = \bigcup_{v \in N[s]} \partial \hat{B}_{r-1}(v)$
be the union of the previous shells of its neighbors.
For each maximal interval $J$ in $\{1,\ldots,|R_P|\}$ disjoint from both
$\partial \hat{B}_{r-1}(s)$ and $\partial \hat{B}_{r-2}(s)$,
we compute the interval representation of $U \cap J$ using the query
procedure of Appendix~\ref{sec:interval_searching}.
We start at the left endpoint of $J$ and restrict every query interval
to $J$, using the same interval covering and avoidance data structures
for all such $J$ in the current round.
Together, the reported intervals give the interval representation of
the new shell, since
\[    \partial \hat{B}_r(s) = U \setminus \left( \partial \hat{B}_{r-1}(s) \cup \partial \hat{B}_{r-2}(s) \right).\]

By the restriction argument in Appendix~\ref{sec:algo},
the global $\rho$-stabbing path guarantees that the total number of intervals representing the cumulative balls $\hat{B}_r(s)$ in the orderings $\lambda_P$ over $O(\Delta)$ rounds is bounded by $N_I = \tildeo(n^2\Delta/\rho + n\Delta\rho^3)$. 
Crucially, since each disjoint shell is defined as $\partial\hat{B}_r(s) = \hat{B}_r(s) \setminus \hat{B}_{r-1}(s)$, the size of its 1D interval representation satisfies $|\textsf{Rep}_{\lambda_P}(\partial\hat{B}_r(s))| \le |\textsf{Rep}_{\lambda_P}(\hat{B}_r(s))| + |\textsf{Rep}_{\lambda_P}(\hat{B}_{r-1}(s))| + 1$. Summing this over all $s \in V$ and all $r \in O(\Delta)$ rounds merely introduces a constant factor of 2 to the total interval complexity. 
Thus, the preceding bound applies to both the input intervals, which
represent the previous shells, and the output intervals, which represent
the new shells. For a vertex $s$ in round $r$, the number of intervals
$J$ searched is at most one plus the total number of intervals representing
$\partial\hat{B}_{r-1}(s)$ and $\partial\hat{B}_{r-2}(s)$.
Each shell contributes to this count in at most two rounds, and the
additive one contributes $O(n\Delta)$ over all vertices and rounds.
Each search incurs $\tildeo(1)$ overhead in addition to the cost of
reporting its intervals, including when the output is empty. The total
overhead is therefore absorbed in the $\tildeo(n^2\Delta/\rho+n\Delta\rho^3)$
bound above.

Furthermore, since the shells $\partial\widehat{B}_r(s)$ are pairwise
disjoint over all $r$ for each fixed vertex $s$, the total length of all
input intervals over all vertices and rounds is at most $n^2$. The same
bound holds for the output intervals, since the search for $s$ in round
$r$ reports precisely the intervals of $\partial\widehat{B}_r(s)$.
Consequently, the total length $L_I$ of all input and output intervals
is $O(n^2)$.

\subparagraph*{Time complexity.}
Recall that the algorithm consists of the LDD construction, the BFS computations, the global stabbing path construction, and the computation of ball shells:
\[    T_\text{total} = \tildeo\left( \underbrace{n}_{\text{LDD}} + \underbrace{\frac{n^2}{\Delta}}_{\text{BFS}} + \underbrace{n\rho}_{\text{Global Stabbing}} + \underbrace{T_\text{shell}}_{\text{Shell Computation}} \right).\]

For disks of arbitrary radii, applying the analysis of
Lemma~\ref{lem:intervalsearching} to the restricted searches above gives
$T_\text{shell}=\tildeo(L_I/h+h^2N_I)$.
We set $\rho=n^{1/4}$, so
$N_I=\tildeo(n^{7/4}\Delta)$ and $L_I=O(n^2)$.
Choosing $h=n^{1/12}\Delta^{-1/3}$ gives
$T_\text{shell}=\tildeo(n^{23/12}\Delta^{1/3})$.
With $\Delta=n^{1/16}$, both this term and the BFS cost
$n^2/\Delta$ are $\tildeo(n^{2-1/16})$.

For unit disks, the improved bound is
$T_\text{shell}=\tildeo(L_I/h+hN_I)$.
Using the same $\rho=n^{1/4}$ and choosing
$h=n^{1/8}\Delta^{-1/2}$ gives
$T_\text{shell}=\tildeo(n^{15/8}\Delta^{1/2})$.
We set $\Delta=n^{1/12}$ and obtain total time
$\tildeo(n^{2-1/12})$.
In both cases, the LDD and global stabbing-path construction costs
are absorbed by these bounds. The block length $h$ is rounded up
to an integer, which changes the cost by at most a constant factor.

\begin{theorem} \label{thm:diameter_eccentricities}
Given a set of $n$ disks of arbitrary radii in the plane, the exact
diameter of their intersection graph can
be computed in expected $\tildeo(n^{2-1/16})$ time.
For unit-disk graphs, the expected running time improves to
$\tildeo(n^{2-1/12})$.
\end{theorem}

 Note that we indeed compute the exact eccentricities of all vertices, and return their maximum as the diameter. Therefore,
 the exact eccentricities of all vertices can be computed in the same time bound.

\section{Exact distance oracles}\label{sec:distance_DG}

In this section, we construct exact distance oracles for disk graphs using the multicolored Voronoi structures from Section~\ref{sec:voronoi}.
We reuse the interval searching data structure of
Appendix~\ref{sec:DS} and the disjoint-shell computation from
Appendix~\ref{sec:overall_complexity} within the distance oracle
framework of~\cite{chan2025truly}.
This yields a subquadratic-space exact distance oracle for a disk
graph $G$.

We also use an LDD $\mathcal L$ of $G$. However, in this case, 
the running time of the ball-growing approach used in the diameter problem depends on the number of pieces of $\mathcal L$.
To resolve this, the authors of~\cite{chan2025truly} apply different approaches to small pieces and large pieces.
For small pieces, they compute a distance oracle using the following lemma, and for large pieces, they use the ball-growing approach.
In Appendix~\ref{sec:oracle}, we show how to construct a distance oracle for large pieces.
For a value $A$, we say a piece is \EMPH{large} if it has at least $A$ vertices, and \EMPH{small}, otherwise.

\begin{lemma}[\cite{chan2025truly}] \label{lem:smallpiece}
Let $G = (V, E)$ be a graph with bounded distance VC-dimension $d$, and $P$ be an induced subgraph of $G$ with boundary $\partial P$ and diameter $\Delta$. There exists a
distance oracle that answers distances from any vertex $s\in P$ and any vertex $t\in G$ with $O(n\cdot |\partial P|+|P|^d)$ 
space and $O(\log |\partial P|)$ query time.
Furthermore, if $G$ also has bounded generalized distance VC-dimension $d$ and distances from $\partial P$
to all vertices of $G$, the distance oracle can be computed in $\tildeo(n |\partial P| + (|\partial P|^d \Delta^d +|P|)\cdot T(P))$ time,
where $T(P)$ is the time it takes to run vertex weighted BFS on $P$ with weights at most $\Delta$.
\end{lemma}

\subsection{Distance oracle and query algorithm}\label{sec:oracle}
In this subsection, we describe the distance oracle and its query algorithm.
Unlike the diameter problem, any vertex of $G$ can be a query vertex. In particular, given any two vertices $s$ and $t$, we are required to compute $d_G(s,t)$ efficiently.
For each large piece $P \in \mathcal{L}$, let $s_P \in \partial P$ be an arbitrary boundary vertex.
We compute $d_G(s_P,\cdot)$ for all vertices of $G$.
Then for any query vertices $s\in P$ and $t\in V$, it is sufficient to compute $\tau:=d_G(s,t)-d_G(s_P,t)$.
Due to the triangle inequality, we have $-\Delta \leq \tau \leq \Delta$.

We formulate this idea in the following. For each piece $P$ of $\mathcal L$,
define the offset function $\omega_P(t)=d_G(s_P,t)$. We then consider the offset-ball system $B^{\omega_P}_\tau(s)=\{t\in V \mid d_G(s,t)\le \tau+\omega_P(t)\}$.
Since $\omega_P$ is an offset function, this family falls within the offset-ball framework of Appendix~\ref{sec:preliminaries}; hence, by Lemma~\ref{lem:offset-ball-dual-vc}, it has bounded dual VC-dimension, and by Lemma~\ref{lem:disk-offset-stabbing}, it admits a $\rho$-stabbing path $\lambda_\omega$.
For every boundary vertex $p\in\partial P$ and every $\tau\in[-\Delta,\Delta]$, we explicitly compute the representation of $B_\tau^{\omega_P}(p)$ using the precomputed distances from $p$ to all vertices of $G$. 
For every non-boundary vertex $s\in P\setminus\partial P$, we initialize $B_{-\Delta-1}^{\omega_P}(s):=\emptyset$. 
Then, by increasing $\tau$ from $-\Delta$ to $\Delta$, we use the representations of $B_{\tau-1}^{\omega_P}(v)$ for all $v\in P$ to compute the representation of $B_\tau^{\omega_P}(s)$ for every non-boundary vertex $s\in P\setminus\partial P$.
Additionally, when $\tau=-\omega_P(s)$, we insert $s$ into $B_\tau^{\omega_P}(s)$.

As before, to improve the overall running time, we use the shell computation approach: 
For each $s\in P$, let
$\partial B^{\omega_P}_\tau(s) = B^{\omega_P}_\tau(s) \setminus B^{\omega_P}_{\tau-1}(s)$.
Then it is sufficient to compute $\partial B^{\omega_P}_\tau(s)$ for all $s\in P$ and for all $\tau\in[-\Delta,\Delta]$.
The interval representation of all these shells for a fixed $s\in P$ has $O(n)$ complexity.
For each non-boundary vertex $s\in P\setminus\partial P$, we compute
the interval representation of the new shell using the restricted search
of Appendix~\ref{sec:overall_complexity}.
In round $\tau$, the input intervals for each vertex $v\in P$ represent
$\partial B^{\omega_P}_{\tau-1}(v)$. For the query at $s$, we search
only the maximal intervals disjoint from both
$\partial B^{\omega_P}_{\tau-1}(s)$ and $\partial B^{\omega_P}_{\tau-2}(s)$.
When $\tau=-\omega_P(s)$, we also add $s$ itself to the new shell, as above.

However, 
to support distance queries, we indeed need the interval representation of the offset ball $B^{\omega_P}_\tau(s)$; maintaining shells is not sufficient.
Therefore, after computing all the shells, we recover the interval representations of all offset balls $B^{\omega_P}_\tau(s)$
using the following formula:
\[ B^{\omega_P}_\tau(s) =  \left( B^{\omega_P}_{\tau-1}(s) \cup \partial B^{\omega_P}_{\tau}(s) \right). \]

\subparagraph*{Query algorithm.}
We process a distance query $(s,t)$ as follows.
Let $P$ be the piece containing $s$. 
If $P$ is a \emph{small} piece (i.e., $|P| < A$), we directly query the localized distance oracle constructed via Lemma~\ref{lem:smallpiece}, which returns the exact distance in $O(\log |\partial P|) = O(\log n)$ time. If $P$ is a \emph{large} piece (i.e., $|P| \ge A$), 
we first retrieve the precomputed value $\omega_P(t)$ in $O(1)$ time. Since  $B^{\omega_P}_{\tau}(s)$ monotonically includes targets as $\tau$ grows, we simply execute a discrete binary search over the offset domain $\tau \in [-\Delta, \Delta]$.
At each step, verifying whether $t\in B^{\omega_P}_{\tau}(s)$ takes $O(\log n)$ time. The binary search resolves in $O(\log \Delta \cdot \log n) = \tildeo(1)$ deterministic query time. The exact shortest-path distance is then returned as $d_G(s,t)=\omega_P(t)+\tau_{\min}$, where $\tau_{\min}$ is the smallest valid offset found.

\subsection{Time and space complexity}\label{sec:oracle-complexity}
In this subsection, we analyze the construction time, space usage, and query time of the distance oracle.

The overall construction time heavily relies on the efficiency of handling LDD pieces. As defined in Appendix~\ref{sec:oracle}, the offset function $\omega_P(t) = d_G(s_P, t)$ depends on the specific piece $P$. Consequently, the offset-ball systems differ across pieces, meaning a separate $\rho$-stabbing path $\lambda_{\omega_P}$ must be computed for each piece. Constructing a $\rho$-stabbing path takes $\tildeo(n\rho)$ time per piece. If we naively applied this to all pieces in $\mathcal{L}$, the time complexity would be $\tildeo(n\rho \cdot |\mathcal{L}|)$, which could easily exceed our subquadratic target since $|\mathcal{L}|$ can be up to $\Theta(n)$.
This is why we handle the small pieces and large pieces separately.  
\begin{itemize}
    \item For \emph{small pieces} ($|P| < A$), we construct the distance oracles using Lemma~\ref{lem:smallpiece}. Since $d=4$ and $T(P) = \tildeo(|P|)$, the total construction time is bounded by 
\[
T_{\text{small}} = \sum_{P \in \mathcal{L}_{\text{small}}} \tildeo(n|\partial P| + |P|^2 + |\partial P|^4 \Delta^4 |P|).
\]
 Applying $\sum_P |\partial P| = \tildeo(n/\Delta)$, the first term easily evaluates to $\tildeo(n^2/\Delta)$. The middle term sums to at most $nA$. For the last term, since $|\partial P| \le |P| < A$, we have $\sum_P |\partial P|^4 \Delta^4 |P| \le \Delta^4 A^4 \sum_P |\partial P| = \tildeo(nA^4\Delta^3)$. Therefore, $T_{\text{small}} = \tildeo(n^2/\Delta + nA + nA^4\Delta^3)=\tildeo(n^2/\Delta+nA^4\Delta^3)$.  
    \item For {large pieces} ($|P| \ge A$), we apply the offset-ball and disjoint-shell approach. Crucially, since each large piece contains at least $A$ vertices, there are at most $n/A$ large pieces. Thus, the total time to compute the independent $\rho$-stabbing paths across all large pieces is bounded by $\tildeo(n\rho \cdot (n/A)) = \tildeo(n^2\rho/A)$.
\end{itemize}

The overall construction time is as follows.
\[
    T_{\text{total}} = \tildeo\Bigg( \underbrace{n}_{\text{LDD}} + \underbrace{\frac{n^2}{\Delta}}_{\text{BFS}} + \underbrace{T_{\text{small}}}_{\text{Small Pieces}} + \sum_{P \in \mathcal{L}_{\text{large}}} \underbrace{n\rho}_{\text{Stabbing Path}} + \underbrace{T_{\text{shell}}}_{\text{Shell Computation}} \Bigg).
\]
The large pieces are disjoint, so $L_I=O(n^2)$ and
$N_I=\tildeo(n^2\Delta/\rho+n\Delta\rho^3)$.
We choose $\rho\le n^{1/4}$, which simplifies the latter bound to
$N_I=\tildeo(n^2\Delta/\rho)$.

For disks of arbitrary radii, set
\[
\rho=n^{1/6},\qquad \Delta=n^{1/24},\qquad
A=n^{5/24},\qquad h=n^{1/24}.
\]
Then $N_I=\tildeo(n^{15/8})$, and
$T_\text{shell}=\tildeo(L_I/h+h^2N_I)
=\tildeo(n^{2-1/24})$.
The BFS cost $n^2/\Delta$, the large-piece stabbing-path cost
$n^2\rho/A$, and the small-piece cost $nA^4\Delta^3$
have the same bound.

For unit disks, set
\[
\rho=n^{3/20},\qquad \Delta=n^{1/20},\qquad
A=n^{1/5},\qquad h=n^{1/20}.
\]
Now $N_I=\tildeo(n^{19/10})$, and the improved shell cost is
$T_\text{shell}=\tildeo(L_I/h+hN_I)
=\tildeo(n^{2-1/20})$.
The remaining three terms are also $\tildeo(n^{2-1/20})$.

In either case, reconstructing and storing the cumulative offset-ball
representations costs $\tildeo(N_I)$.
The boundary-distance tables and the small-piece oracles use
$\tildeo(n^2/\Delta)$ space in total.
The auxiliary geometric structures use no more space than their
construction time. Thus the total space is
$\tildeo(n^{2-1/24})$ for disks of arbitrary radii and
$\tildeo(n^{2-1/20})$ for unit disks.

\begin{theorem} \label{thm:distance_oracle}
Given a set of $n$ disks of arbitrary radii in the plane, one can
construct an exact distance oracle for
their intersection graph in expected $\tildeo(n^{2-1/24})$ time
using $\tildeo(n^{2-1/24})$ space.
Each query takes deterministic $\tildeo(1)$ time.
For unit disks, the construction time and space improve to
$\tildeo(n^{2-1/20})$.
\end{theorem}

\end{document}